\documentclass[aps,prx,twocolumn,amsmath,amssymb,10pt,aps,longbibliography,superscriptaddress,citeautoscript,bibnotes,footinbib]{revtex4-2}
\PassOptionsToPackage{dvipsnames}{xcolor}
\usepackage[T1]{fontenc}
\usepackage{amsthm,bm,graphicx,booktabs,microtype}
\usepackage[colorlinks=true,linkcolor=blue,citecolor=blue,urlcolor=blue]{hyperref}
\graphicspath{{../code/qshift_tfim_variance/results_word_crossover/}}
\usepackage[english]{babel}
\usepackage{draftcopy}
\usepackage{graphicx}
\usepackage{verbatim}
\usepackage{color} 
\usepackage{ulem}
\usepackage{amsmath}
\usepackage{algorithm}
\usepackage{algpseudocode}
\usepackage{mathrsfs}
\usepackage{array}[=2016-10-06]
\usepackage{makecell}
\usepackage{algorithm,algcompatible,amsmath,mathtools}

\usepackage{bm}
\usepackage{latexsym}
\usepackage{graphics}
\usepackage{dsfont}
\usepackage{amssymb}
\usepackage{tabularx}
\usepackage{bbm}
\usepackage{bbold}
\usepackage{tikz}
\usetikzlibrary{quantikz}
\usepackage[colorlinks=true]{hyperref}   
\usepackage[dvipsnames]{xcolor}

\newcommand{\qshiftplus}{\texorpdfstring{qSHIFT\textsuperscript{+}}{qSHIFT+}}
\newcommand{\E}{\mathbb E}
\newcommand{\Var}{\operatorname{Var}}
\newcommand{\sgn}{\operatorname{sgn}}
\newcommand{\ad}{\operatorname{ad}}
\newcommand{\svec}{\vec{s}}
\newcommand{\omegavec}{\vec{\omega}}
\newcommand{\norm}[1]{\lVert #1\rVert}
\newcommand{\R}{\mathcal R}

\newcommand{\Tr}{\operatorname{Tr}}
\algnewcommand\INPUT{\item[\textbf{Input:}]}%
\algnewcommand\OUTPUT{\item[\textbf{Output:}]}%
\algnewcommand\RETURN{\item[\textbf{return}]}%
\newtheorem{theorem}{Theorem}
\newtheorem{lemma}[theorem]{Lemma}
\newtheorem{proposition}[theorem]{Proposition}
\newtheorem{corollary}[theorem]{Corollary}
\theoremstyle{remark}

\begin{document}
\title{\qshiftplus{}: Higher-Order Simulation of Density-Matrix Dynamics {via Signed Ensembles}}
\hypersetup{pdftitle={qSHIFT+: Higher-Order Simulation of Density-Matrix Dynamics via Signed Ensembles}}
\author{Sangjin Lee}
\thanks{Electronic Address: sangjin5190@gmail.com}
\affiliation{Quantum Universe Center, Korea Institute for Advanced Study, Seoul 02455, South Korea}

\author{Sangkook Choi}
\thanks{Electronic Address: sangkookchoi@kias.re.kr}
\affiliation{School of Computational Sciences, Korea Institute for Advanced Study}
\affiliation{Quantum Universe Center, Korea Institute for Advanced Study, Seoul 02455, South Korea}

\date{\today}

\begin{abstract}
Simulating density-matrix dynamics is an important building block for early fault-tolerant quantum algorithms. This regime calls for accurate estimation with limited circuit depths and qubit counts while keeping sampling costs manageable. Here, we propose \qshiftplus{}, an auxiliary-gate sampling protocol for higher-order simulation of density-matrix dynamics using signed ensembles. { \qshiftplus{} achieves higher-order precision by matching the Taylor expansion of the ideal dynamics using signed sampling weights, which can lead to a sign problem}. Auxiliary gates enable us to adjust the sampling weights and balance circuit length against sampling cost. We prove that a number of auxiliary gates cubic in the matching order suffices to bound the signed-sampling overhead by a constant. For a fixed Hamiltonian and evolution time, the gate {complexity} per circuit scales polylogarithmically with the inverse bias tolerance. For observables with norm at most one, the sampling complexity scales quadratically with the inverse statistical tolerance. Neither bound depends explicitly on the number of Hamiltonian terms. Sampling weights are computed by solving a Hamiltonian-independent linear system whose dimension equals the matching order, while the quantum circuits require neither ancillary qubits nor controlled operations. By making the resource demands of accurate dynamics estimation explicit, \qshiftplus{} opens a route to incorporating this primitive into early fault-tolerant quantum algorithms.
\end{abstract}

\maketitle
\section{Introduction}
Quantum simulation is a central application of quantum computing, offering a way to study quantum systems whose exponentially large Hilbert spaces make classical calculations difficult~\cite{Lloyd1996}. Among its central tasks is predicting the dynamics generated by a Hamiltonian. In many applications, the quantities of interest are the expectation values of observables at different evolution times, which describe the dynamics of physical quantities such as magnetization, particle density, and current.

 {Estimating density-matrix dynamics} is an important building block for algorithms in the early fault-tolerant quantum computing (EFTQC) era. For example, ground-state energy estimation and observable computation can use expectation-value measurements of time-evolution circuits, including ancilla-assisted circuits, together with classical post-processing~\cite{LinTong2022EFTGSEE,QZMC}. In this regime, error-corrected logical operations become available, but logical-qubit counts and executable circuit depths remain limited~\cite{Katabarwa2024}. These constraints place stringent requirements on the  {simulation and observable-estimation routines} underlying such algorithms{, which must achieve}  {the target precision} with limited quantum resources while keeping the cost of repeated measurements manageable. This motivates improved estimation protocols that combine short circuits and modest ancillary-qubit requirements with controlled sampling overhead.

Two representative approaches to  {simulating density-matrix dynamics} are Trotterization and qDRIFT. For a Hamiltonian \(H=\sum_{i=1}^{L}h_iH_i\), Trotter--Suzuki product formulas permit systematic error reduction through smaller time steps or higher-order constructions~\cite{Suzuki1991,Childs2021}. Higher-order formulas can achieve  {gate complexity} bounds with subquadratic time dependence, but standard formulas traverse the Hamiltonian terms at each step and therefore carry an explicit factor of \(L\). By sampling terms instead, qDRIFT  {avoids this explicit dependence on the number of Hamiltonian terms} and uses positive sampling probabilities ~\cite{Campbell2019}. However, qDRIFT matches the target evolution only to first order in the time step, limiting the rate at which the estimation bias decreases with circuit length. Building on randomized simulation, qSWIFT achieves higher-order observable estimation, but its correction circuits require an ancilla qubit and controlled operations~\cite{Nakaji2024}. These considerations motivate a protocol that combines a  {gate complexity} bound  {without explicit dependence on the number of Hamiltonian terms},  {improved dependence on target precision}, and controlled sampling overhead, using  {the same gate set as qDRIFT~\cite{Campbell2019}} without ancillary qubits or controlled operations.

The qSHIFT protocol  {achieves higher-order density-matrix dynamics with signed ensembles} while retaining the elementary gate set of qDRIFT, without ancillary qubits or controlled operations~\cite{Lee2026}. These advantages come with a sign problem. Cancellations between positive and negative contributions can lead to large sampling overhead, as in other quasiprobability estimators~\cite{Pashayan2015,Temme2017}.

In this work, we introduce \qshiftplus{},  {a protocol for simulating density-matrix dynamics with signed ensembles} that adds auxiliary gates to single-round qSHIFT. These additional gates provide freedom to control the signed sampling weights without lowering the matching order. We prove that this construction bounds the sampling overhead associated with the sign problem by a constant while achieving gate complexity that scales polylogarithmically with the  {inverse target precision while using}  {the same gate set as qDRIFT~\cite{Campbell2019}} and requires neither ancillary qubits nor controlled operations.

The remainder of this paper is organized as follows. Section~\ref{sec:single} reviews single-round qSHIFT and its sampling overhead. Section~\ref{sec:auxiliary} introduces auxiliary gate sampling, and Sec.~\ref{sec:rational-interpolation} constructs the matching weights through rational interpolation. Section~\ref{sec:sampling-variance} establishes bounded sampling overhead, while Sec.~\ref{sec:bias} derives the bias and gate-complexity bounds. Section~\ref{sec:numerical-results} presents numerical tests on a transverse-field Ising chain. Section~\ref{sec:discussion} compares resource requirements and discusses implementation, and Sec.~\ref{sec:conclusion} concludes. The appendices provide supporting derivations and proofs. The main notation is summarized in Table~\ref{tab:notation}.

\begin{table*}[t]
\caption{Notation for circuits, moment matching, and dimensionless time.}
\label{tab:notation}
\centering
\small
\renewcommand{\arraystretch}{1.2}
\begin{tabular}{@{}p{0.19\textwidth}p{0.77\textwidth}@{}}
\toprule
\textbf{Symbol} & \textbf{Meaning}\\
\midrule
\(\svec,\ \mathcal S_N\) & Gate-label sequence \((s_1,\ldots,s_N)\) and its index set \(\mathcal S_N=\{1,\ldots,L\}^N\).\\
\(\vec n\) & Ordered positive block lengths, with \(\sum_{j=1}^{|\vec n|} n_j=N\). \(|\vec n|\) is the number of blocks.\\
\(\vec\ell,\ p_{\vec\ell}\) & Block-label vector and its  {independent-sampling probability}. \(|\vec\ell|=|\vec n|\).\\
\(\sigma(\vec\ell,\vec n)\) & Gate sequence formed by repeating each label \(\ell_j\) exactly \(n_j\) times.\\
\(\omegavec,\ p_{\omegavec}\) & Ordered word indexing a nested commutator and its independent-label probability. \(|\omegavec|\) is its  {order in the Taylor expansion}.\\
\(N,r,a\) & Gates per circuit, matching order, and auxiliary gate count \(a=N-r\), respectively.\\
\(\tau\) & Dimensionless simulation time \(\tau=\lambda\Lambda t\).\\
\(\theta\) & Parameter controlling block-length probabilities and gate-label correlations. \(0\) and \(\infty\) give one shared label and independent labels, respectively.\\
\(B_{\omegavec,\svec}\) & Circuit Taylor coefficient after extracting \((i\lambda t/N)^{|\omegavec|}\). {See} Eq.~\eqref{eq:B}.\\
\(T_{\omegavec}\) & Corresponding ideal Taylor coefficient. {See} Eq.~\eqref{eq:T}.\\
\(f_{\omegavec}(\theta)\) & Moment \(\sum_{\svec\in\mathcal S_N}\pi_\theta(\svec)B_{\omegavec,\svec}\), where \(\pi_\theta\) is the gate-sequence distribution.\\
\bottomrule
\end{tabular}
\end{table*}

\section{Single-round qSHIFT}\label{sec:single}
In this section, we review the single-round qSHIFT construction~\cite{Lee2026}, in which the number of gates (\(N\)) equals the  {matching order} (\(r\)).
We consider a Hamiltonian $H=\sum_{i=1}^L h_iH_i$ with Hermitian operators $H_i$ and
positive coefficients $h_i$. Any negative sign can be absorbed into
the corresponding $H_i$.
We use the operator norm $\norm{\cdot}$ and define
$\lambda=\sum_{i=1}^L h_i$, $p_i=h_i/\lambda$, and
$\Lambda=\max_{1\le i\le L}\norm{H_i}$.
We denote the dimensionless simulation time by \(\tau=\lambda\Lambda t\), retaining \(t\) for physical time.
For an initial density operator $\rho$ and  {an arbitrary bounded Hermitian} observable
$\mathcal Q$, the objective of the qSHIFT protocol is to estimate
\begin{equation*}
 \langle\mathcal Q(t)\rangle_{\mathrm{ideal}}
 =\Tr\left[\rho U^\dagger(t)\mathcal Q U(t)\right],
\end{equation*}
where $U(t)=e^{-iHt}$ and $t\ge0$ throughout.
{The ideally evolved density matrix is $\rho_{\mathrm{ideal}}(t)=U(t)\rho U^\dagger(t)$, and the expectation above equals $\Tr[\mathcal Q\rho_{\mathrm{ideal}}(t)]$.}

The single-round qSHIFT protocol samples one sequence of \(N\) gates from a precomputed distribution. The associated signed ensemble matches the ideal Taylor expansion through degree \(N\).
We use $N=|\svec|$ for the circuit length throughout.
Each sequence $\svec=(s_1,\ldots,s_N)
\in\{1,\ldots,L\}^N$ specifies the circuit
\begin{equation}
\begin{aligned}
 V_{\svec}(t)&=V_{s_1}(t)\cdots V_{s_N}(t),\\
 V_{i=1,\cdots ,L}(t)&=e^{-i\lambda tH_i/N},
\end{aligned}
 \label{eq:gates}
 \end{equation}
as qDRIFT~\cite{Campbell2019} and requires neither ancillary qubits
nor the associated controlled gates ~\cite{Nakaji2024}.
 
Applying $V_{\svec}(t)$ to $\rho$ and measuring $\mathcal Q$
gives the conditional expectation
\begin{equation*}
 \langle\mathcal Q(t)\rangle_{\svec}
 =\Tr\left[\rho V_{\svec}^\dagger(t)\mathcal Q V_{\svec}(t)\right].
\end{equation*}
The qSHIFT ensemble is a signed linear combination of these
expectation values,
\begin{equation*}
 \langle\mathcal Q(t)\rangle_{\mathrm{qSHIFT}}
 =\sum_{\svec\in\mathcal S_N}c_{\svec}
 \langle\mathcal Q(t)\rangle_{\svec}.
\end{equation*}
{Here, the set $\mathcal S_N=\{1,\ldots,L\}^N$ contains all $L^N$ ordered gate-label sequences of length $N$, with repeated labels allowed and}
 \(c_{\svec}\) denotes the real coefficients of the single-round construction { designed} for matching the Taylor expansion through degree \(N\). 
{
Equivalently, single-round qSHIFT represents the density-matrix dynamics by a signed ensemble of circuit output states,
\begin{equation}
\begin{aligned}
 \rho_{\svec}(t)&=V_{\svec}(t)\rho V_{\svec}^\dagger(t),\\
 \rho_{\mathrm{qSHIFT}}(t)&=\sum_{\svec\in\mathcal S_N}c_{\svec}\rho_{\svec}(t).
\end{aligned}
\label{eq:signed-density-ensemble}
\end{equation}
For any observable $\mathcal Q$, linearity of the trace gives
\begin{equation}
\begin{aligned}
 \Tr[\mathcal Q\rho_{\mathrm{qSHIFT}}(t)]
 &=\sum_{\svec\in\mathcal S_N}c_{\svec}\Tr[\mathcal Q\rho_{\svec}(t)]{,}\\
 &=\langle\mathcal Q(t)\rangle_{\mathrm{qSHIFT}}.
\end{aligned}
\label{eq:density-ensemble-expectation}
\end{equation}
The coefficients are chosen independently of $\mathcal Q$, so the same signed ensemble defines estimates for arbitrary observables. Each $\rho_{\svec}(t)$ is a physical density matrix. Their signed combination $\rho_{\mathrm{qSHIFT}}(t)$ is Hermitian and has unit trace because $\sum_{\svec}c_{\svec}=1$, but need not be positive semidefinite. 
}

\subsection{Matching conditions}
To determine $c_{\svec}$, we compare the Taylor expansions
of the sampled and ideal Heisenberg evolutions of \(\mathcal Q\). {Requiring this matching for every $\mathcal Q$ is equivalent to matching the density-matrix evolution in Eq.~\eqref{eq:signed-density-ensemble} for arbitrary initial states.} For an ordered word
$\omegavec=(\omega_1,\ldots,\omega_{|\omegavec|})$, we write $|\omegavec|$ for its length. Let $\mathcal W$ be the set of all finite words over $\{1,\ldots,L\}$, including the empty word. Define
\begin{equation*}
 \ad_{\omegavec}(\mathcal Q)
 =[H_{\omega_1},[H_{\omega_2},\ldots,[H_{\omega_{|\omegavec|}},\mathcal Q]\ldots]].
\end{equation*}
For the empty word $\varnothing$, we set
$|\varnothing|=0$ and $\ad_{\varnothing}(\mathcal Q)=\mathcal Q$.

Expanding the observable evolved by the circuit defined in Eq.~\eqref{eq:gates} gives
\begin{equation}
 V_{\svec}^\dagger(t)\mathcal Q V_{\svec}(t)
 =\sum_{\omegavec\in\mathcal W}\left(\frac{i\lambda t}{N}\right)^{|\omegavec|}
 B_{\omegavec,\svec}\ad_{\omegavec}(\mathcal Q),
 \label{eq:circuittaylor}
\end{equation}
where
\begin{equation}
 B_{\omegavec,\svec}
 =\sum_{\substack{m_1+\cdots+m_N=|\omegavec|\\m_j\ge0}}
 \frac{\delta[\omegavec=s_N^{m_N}\cdots s_1^{m_1}]}
 {\prod_{j=1}^N\Gamma(m_j+1)}.
 \label{eq:B}
\end{equation}
Here, $s^m$ denotes $m$ consecutive copies of the label $s$,
with $s^0$ the empty word and $\delta[S]$ equals
one when the statement $S$ is true and zero otherwise.
The reversed order $s_N,\ldots,s_1$ follows from
$V_{\svec}^\dagger=V_{s_N}^\dagger\cdots V_{s_1}^\dagger$.

For a word \(\omegavec\), { let us} define its independent-label probability as { \(p_{\omegavec}=\prod_{j=1}^{|\omegavec|}p_{\omega_j}\)}, with \(p_{\varnothing}=1\) for the empty word.

For the ideal evolution, substituting $H=\sum_{i=1}^{L} h_i H_i =\lambda\sum_{i=1}^{L} p_iH_i$ into the nested-commutator expansion gives
\begin{equation*}
\begin{aligned}
 U^\dagger(t)\mathcal Q U(t)
 &=\sum_{\omegavec\in\mathcal W}\frac{(i\lambda t)^{|\omegavec|}}{|\omegavec|!}
 p_{\omegavec}
 \ad_{\omegavec}(\mathcal Q),\\
 &=\sum_{\omegavec\in\mathcal W}\left(\frac{i\lambda t}{N}\right)^{|\omegavec|}
 T_{\omegavec}\ad_{\omegavec}(\mathcal Q).
\end{aligned}
\end{equation*}
where
\begin{equation}
 T_{\omegavec}=\frac{N^{|\omegavec|}}{|\omegavec|!}p_{\omegavec}.
 \label{eq:T}
\end{equation}
Matching the coefficients of every ordered word of length at most \(N\) gives the linear equations
\begin{equation}
 \sum_{\svec\in\mathcal S_N}B_{\omegavec,\svec}c_{\svec}=T_{\omegavec},
 \qquad 0\le |\omegavec|\le N.
 \label{eq:matching}
\end{equation}
These matching conditions depend on the Hamiltonian coefficients only through the normalized weights \(p_i=h_i/\lambda\) entering \(T_{\omegavec}\). The matrix \(B_{\omegavec,\svec}\) is determined solely by the gate-label sequences and the combinatorics of the Taylor expansion{ and does not depend} on the operators \(H_i\). Matching each word separately therefore provides sufficient conditions valid for arbitrary \(H_i\), without exploiting operator-specific commutation relations or linear dependencies among the nested commutators.

An explicit solution is obtained by dividing the gate sequence into consecutive blocks. Let \(\mathcal N_N\) be the set of ordered compositions \(\vec n=(n_1,\ldots,n_{|\vec n|})\) with \(n_j\ge1\) and \(\sum_{j=1}^{|\vec n|}n_j=N\). For a block-label vector \(\vec\ell\in\{1,\ldots,L\}^{|\vec n|}\), write \(p_{\vec\ell}\mathrel{\text{=}}\prod_{j=1}^{|\vec\ell|}p_{\ell_j}\) for its  {independent-sampling probability}. We write \(\sigma(\vec\ell,\vec n)\) for the gate sequence obtained by repeating each block label \(\ell_j\) exactly \(n_j\) times. For example, \(\vec\ell=(1,2)\) and \(\vec n=(2,1)\) give \(\sigma(\vec\ell,\vec n)=(1,1,2)\) and \(p_{\vec\ell}=p_1p_2\). The single-round qSHIFT coefficients are
\begin{equation}
\begin{aligned}
 c_{\svec}
 &=\sum_{\vec n\in\mathcal N_N}\omega_N(\vec n)
\sum_{\vec\ell\in\{1,\ldots,L\}^{|\vec n|}}
 p_{\vec\ell}\,\delta[\svec=\sigma(\vec\ell,\vec n)],
\end{aligned}
\label{eq:single-round-coefficients}
\end{equation}
where the signed block weight is
\begin{equation}
 \omega_N(\vec n)=
 (-1)^N\frac{(-N)^{|\vec n|}}{\Gamma(|\vec n|+1)\prod_{j=1}^{|\vec n|}n_j}.
\label{eq:single-round-block-weight}
\end{equation}
The inner sum runs over all block-label vectors \(\vec\ell\), each with probability \(p_{\vec\ell}\). Adjacent blocks may have the same label, so all block decompositions producing \(\svec\) contribute to its coefficient. Appendix~\ref{solution} verifies this order-\(N\) solution.

\begin{figure}[t]
 \centering
 \includegraphics[width=\columnwidth]{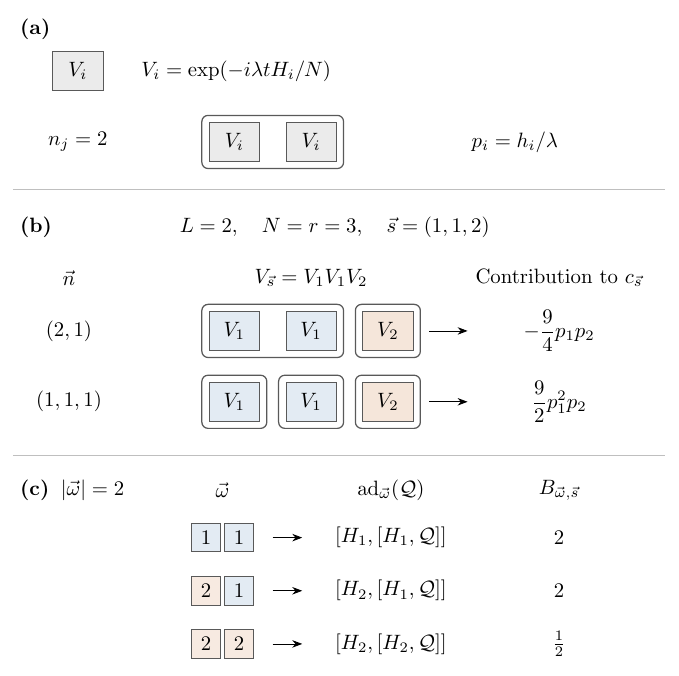}
 \caption{Gate blocks and Taylor words in single-round qSHIFT. (a) A square box denotes an elementary gate \(V_i\). A rounded outline groups gates sharing one independently sampled label \(i\),  {sampled} with probability \(p_i\). {The} illustrated block has length \(n_j=2\). (b) For \(L=2\), \(N=r=3\), and \(\svec=(1,1,2)\), the two compatible compositions are \(\vec n=(2,1)\) and \((1,1,1)\). Their displayed contributions sum to \(c_{\svec}\). Colors identify Hamiltonian labels, so distinct blocks may have the same color. (c) All nonzero words of length \(|\omegavec|=2\) for the same sequence, their nested commutators, and their coefficients \(B_{\omegavec,\svec}\). These coefficients collect all gate Taylor-power selections producing each word, after extracting \((i\lambda t/N)^2\). The word \((1,2)\) has zero coefficient.}
 \label{fig:blocksampling}
\end{figure}

Figure~\ref{fig:blocksampling} illustrates the gate and block notation, the complete block decomposition of a fixed sequence, and its nonzero second-order Taylor words.

The empty-word condition gives
$\sum_{\svec\in\mathcal S_N}c_{\svec}=1$.
These matching conditions ensure agreement through degree \(N\) for arbitrary \(\{H_i\}\) and \(\mathcal Q\). For { given \(N\), Hamiltonian, observable,} taking the trace with \(\rho\) gives,
\begin{equation}
 \langle\mathcal Q(t)\rangle_{\mathrm{qSHIFT}}
 -\langle\mathcal Q(t)\rangle_{\mathrm{ideal}}
 =\mathcal{O}_{N}\left(\left( \frac{ \lambda t}{ N}\right)^{N+1}\right).
 \label{eq:matchingbias}
\end{equation}
We next describe the signed sampling procedure for this construction.

%

\subsection{Quasiprobability sampling and variance}\label{sec:single-sampling}
The coefficients obtained from the matching equations { may be
negative}. Following the qSHIFT sampling prescription~\cite{Lee2026},
we convert them into a probability distribution { using} a signed weight
\begin{equation*}
 Z=\sum_{\svec\in\mathcal S_N}|c_{\svec}|,\qquad
 q_{\svec}=\frac{|c_{\svec}|}{Z},\qquad
 W_{\svec}=Z\sgn(c_{\svec}).
\end{equation*}
Since \(\sum_{\svec\in\mathcal S_N}c_{\svec}=1\), the average sign under \(q_{\svec}\) is
\begin{equation}
 \E_q[\sgn(c_{\svec})]
 =\sum_{\svec\in\mathcal S_N}\frac{|c_{\svec}|}{Z}\sgn(c_{\svec})
 =\frac1Z.
 \label{eq:average-sign-normalization}
\end{equation}
Thus, \(Z\) is the inverse average sign and sets the magnitude of the signed weight \(W_{\svec}\).

To isolate the sampling cost induced by these signed coefficients,
we assume that each circuit expectation
$\langle\mathcal Q(t)\rangle_{\svec}$ is {obtained} exactly.
 {Sampling} $\svec$ from $q_{\svec}$ and assigning the weight
$W_{\svec}$ recovers the signed ensemble in expectation,
\begin{equation*}
\begin{aligned}
 \E_q\left[W_{\svec}\langle\mathcal Q(t)\rangle_{\svec}\right]
 &=\sum_{\svec\in\mathcal S_N}q_{\svec}W_{\svec}
 \langle\mathcal Q(t)\rangle_{\svec}{,}\\
 &=\sum_{\svec\in\mathcal S_N}c_{\svec}\langle\mathcal Q(t)\rangle_{\svec}
 =\langle\mathcal Q(t)\rangle_{\mathrm{qSHIFT}}.
\end{aligned}
\end{equation*}

The difference from the ideal expectation is the matching bias
in Eq.~\eqref{eq:matchingbias}. 
The exact circuit sampling-variance is
\begin{equation}
\begin{aligned}
 &\Var_q\left(W_{\svec}\langle\mathcal Q(t)\rangle_{\svec}\right){,}\\
=&Z^2\sum_{\svec\in\mathcal S_N}q_{\svec}\langle\mathcal Q(t)\rangle_{\svec}^2
 -\langle\mathcal Q(t)\rangle_{\mathrm{qSHIFT}}^2{,}\\
\end{aligned}
 \label{eq:circuitvariance}
\end{equation}
Let \(\widehat Q_{n_{\rm samp}}\) be the  {estimator obtained by averaging} \(n_{\rm samp}\) independent weighted circuit expectations. Since \(|\langle\mathcal Q(t)\rangle_{\svec}|\le\norm{\mathcal Q}\), Eq.~\eqref{eq:circuitvariance} gives, for a nonzero observable and every \(t\ge0\),
\begin{equation}
 \frac{\Var(\widehat Q_{n_{\rm samp}})}{\norm{\mathcal Q}^2}
 \le\frac{Z^2}{n_{\rm samp}}.
 \label{eq:general-circuit-sampling-bound}
\end{equation}
Consequently, \(n_{\rm samp}\ge\lceil Z^2/\varepsilon_{\rm stat}^2\rceil\) suffices for statistical error at most \(\varepsilon_{\rm stat}\norm{\mathcal Q}\) about the qSHIFT ensemble mean. 

{ Observe that }signed sampling introduces a sign problem{ because cancellations} between positive and negative contributions can make the sampling fluctuations large compared with the desired expectation. This effect can persist even at zero time, when all circuits yield the same expectation value but their signed weights still fluctuate. Expanding about this point isolates the variance due to these weights and its finite-time correction. To show {this, we keep} \(N\) and the coefficients fixed and expand about \(t=0\). For finite times satisfying \(\lambda\Lambda t/N<1\), and with \(\langle\mathcal Q(0)\rangle=\Tr(\rho\mathcal Q)\), we have
\begin{equation}
\begin{aligned}
 \langle\mathcal Q(t)\rangle_{\svec}
 &=\langle\mathcal Q(0)\rangle+\frac{i\lambda t}{N}\sum_{j=1}^N\Tr\left(\rho[H_{s_j},\mathcal Q]\right),\\
 &\quad+\mathcal{O}\left((\lambda\Lambda t)^2\norm{\mathcal Q}\right).
\end{aligned}
 \label{eq:circuitperturbative}
\end{equation}
Substituting this expansion into Eq.~\eqref{eq:circuitvariance} gives
\begin{equation*}
\begin{aligned}
 &\Var_q\left(W_{\svec}\langle\mathcal Q(t)\rangle_{\svec}\right)=(Z^2-1)\langle\mathcal Q(0)\rangle^2+\mathcal{O}\left(\lambda\Lambda tZ^2\norm{\mathcal Q}^2\right).
\end{aligned}
\end{equation*}
At \(t=0\), the variance is exactly \((Z^2-1)\langle\mathcal Q(0)\rangle^2\). {Whenever} \(Z>1\) and \(\langle\mathcal Q(0)\rangle\ne0\), signed reweighting produces fluctuations even though the circuit expectations are identical. This is a cost of the chosen sampling estimator. Appendix~\ref{app:perturbative} gives an explicit remainder bound. Thus, high-order matching must be accompanied by control of \(Z\) to ensure a small sampling overhead.



For the \(N\)-gate construction of { the single round qSHIFT}, Appendix~\ref{solution} gives the bound
\begin{equation}
 Z\le\frac{\Gamma(2N)}{\Gamma(N)\Gamma(N+1)}.
 \label{eq:fullmass}
\end{equation}
Stirling's formula gives \(Z^2=\mathcal{O}(16^N/N)\), and hence the same upper bound for \(Z^2-1\), independently of \(L\). Combining Eqs.~\eqref{eq:fullmass} and \eqref{eq:general-circuit-sampling-bound}, a sufficient circuit sampling complexity for single-round qSHIFT is
\begin{equation*}
 n_{\rm samp}^{\mathrm{qSHIFT}}
 =\mathcal{O}\left(\frac{16^N}{N\varepsilon_{\rm stat}^2}\right),
 \qquad N=r,\quad 0<\varepsilon_{\rm stat}\le1.
\end{equation*}
which is an exponentially growing upper bound, not a lower bound on the required sample count. {Contributions from different block decompositions to the same coefficient $c_{\svec}$ can cancel before its absolute value is taken. Below, we show that an} auxiliary-gate construction provides additional freedom to control \(Z\) while retaining the desired matching order 

{\section{Auxiliary gate sampling for \qshiftplus{}}\label{sec:auxiliary}}
We develop \qshiftplus{}, a sampling {protocol} that builds on the higher-order matching principle and the block structure of single-round qSHIFT~\cite{Lee2026}. As made explicit in Eq.~\eqref{eq:single-round-coefficients}, this solution already contains the qDRIFT label probabilities \(p_i=h_i/\lambda\)~\cite{Campbell2019}. {For} each block decomposition, one label is  {sampled} independently per block and repeated throughout that block, giving the joint probability \(p_{\vec\ell}\). Unit-length blocks recover the independent gate-label distribution of qDRIFT, while longer blocks introduce correlations. The signed weights \(\omega_N(\vec n)\) combine these block distributions to enforce higher-order matching. Thus, the solution already combines qDRIFT label sampling, block correlations, and signed matching.

We now distinguish the required  {matching order} \(r\) from the circuit length \(N\), and introduce \(a=N-r\ge0\) auxiliary gate positions. We retain the block-label sampling rule and the elementary gates \(V_i=\exp(-i\lambda tH_i/N)\). {To match the Taylor expansion coefficients of the signed combination of sampled evolutions with those of the ideal evolution up to order \(r\), we require
\begin{equation}
 \sum_{\svec\in\mathcal S_N}B_{\omegavec,\svec}c_{\svec}=T_{\omegavec},
 \qquad 0\le |\omegavec|\le r\le N.
\label{eq:auxiliary-matching}
\end{equation}
with \(B_{\omegavec,\svec}\)(Eq.~\eqref{eq:B}) and \(T_{\omegavec}\)(Eq.~\eqref{eq:T})}. 
{ We note that for \(N=r\), }Eq.~\eqref{eq:matching} uniquely determines the coefficients \(c_{\svec}\). For \(a=N-r>0\), the matching system is underdetermined, providing additional freedom in choosing the coefficients.

The signed sampling identities of Sec.~\ref{sec:single} apply to the new coefficients as well. Rather than optimizing a separate coefficient for every possible length-\(N\) gate sequence, we reorganize the inherited block structure into a family of normalized, nonnegative circuit distributions. Each circuit distribution first samples a block-length vector and then independently  {samples} one label per block with probability \(p_i\), repeating the corresponding gate throughout that block [Fig.~\ref{fig:blocksampling}(b)]. We choose nonnegative weights for the block-length vectors and normalize them to define a probability distribution. Varying these probabilities controls correlations among gates.

We then choose a signed combination of these positive distributions that satisfies the matching conditions with bounded total absolute weight. {The additional gates allow the block-length distributions and their signed combination weights to be adjusted while preserving the matching conditions.} These choices preserve the single-round qSHIFT matching principle while controlling both the sampling overhead and the higher-order terms governing the bias, yielding favorable scaling of both circuit length and sampling complexity at the  {target precision}.

In this section and the subsequent analysis of \qshiftplus{}, \(c_{\svec}\) denotes the coefficient assigned to the complete \(N\)-gate sequence \(\svec\), where \(N=r+a\). {The corresponding {signed density-matrix ensemble is} $\rho_{\mathrm{qSHIFT}^{+}}(t)=\sum_{\svec\in\mathcal S_N}c_{\svec}\rho_{\svec}(t)$ and {the ensemble expectation of the target observable is} \(\langle\mathcal Q(t)\rangle_{\mathrm{qSHIFT}^{+}}=\sum_{\svec\in\mathcal S_N}c_{\svec}\langle\mathcal Q(t)\rangle_{\svec}\) {which equals} $\Tr[\mathcal Q\rho_{\mathrm{qSHIFT}^{+}}(t)]$ for any bounded Hermitian $\mathcal Q$~
(Eq.~\eqref{eq:density-ensemble-expectation}).} We explicitly identify the \(N=r\) single-round qSHIFT coefficients when referring to them.

\subsection{Positive sampling distributions}
We first recall the block-sampling structure of single-round qSHIFT. Figure~\ref{fig:blocksampling}(b) illustrates sampling for fixed block lengths. We  {sample} one Hamiltonian label independently for each block with probability \(p_i\), and repeat that label at every gate position in the block. For the sequence \(\svec=(1,1,2)\), the decompositions \((2,1)\) and \((1,1,1)\) give conditional label probabilities \(p_1p_2\) and \(p_1^2p_2\), respectively. In the latter case, the first two blocks independently sample their labels and happen to select the same label. This defines a normalized, nonnegative distribution over complete gate sequences for each fixed decomposition. Equation~\eqref{eq:single-round-coefficients} combines these distributions with weights \(\omega_N(\vec n)\), whose signs alternate with the number of blocks \(|\vec n|\) through the factor \((-N)^{|\vec n|}\).

The large sampling overhead of single-round qSHIFT arises from the signed coefficients. To reduce this overhead, we seek positive distributions over gate sequences whose signed combination reduces the absolute sum of the resulting sequence coefficients while preserving the matching conditions. We construct these distributions by retaining the same block decompositions and label-sampling rule and introducing nonnegative block weights.

Motivated by the factor \((-N)^{|\vec n|}\) in Eq.~\eqref{eq:single-round-block-weight}, we introduce positive block weights proportional to \(\theta^{|\vec n|}/(|\vec n|!\prod_{j=1}^{|\vec n|}n_j)\) with \(\theta>0\). This amounts to replacing \((-N)^{|\vec n|}\) by \(\theta^{|\vec n|}\) and dropping the common sign \((-1)^N\) before normalization. { {To obtain a probability distribution, we impose} the normalization condition \(\sum_{\vec n\in\mathcal N_N}w_\theta(\vec n)=1\) which gives} the following weights (see Lemma~\ref{lem:finite} in Appendix~\ref{app:qshiftplus-sampling}).
\begin{equation}
 w_\theta(\vec{n})=
 \frac{\Gamma(N+1)\Gamma(\theta)}{\Gamma(\theta+N)}
 \frac{\theta^{|\vec n|}}{\Gamma(|\vec n|+1)\prod_{j=1}^{|\vec n|}n_j}.
 \label{eq:w}
\end{equation}

Averaging the conditional gate-sequence distributions over block decompositions with weights \(w_\theta(\vec n)\) gives
\begin{equation*}
\begin{aligned}
 \pi_\theta(\svec)
 &=\sum_{\vec n\in\mathcal N_N}w_\theta(\vec n)
\sum_{\vec\ell\in\{1,\ldots,L\}^{|\vec n|}}
 p_{\vec\ell}\,\delta[\svec=\sigma(\vec\ell,\vec n)].
\end{aligned}
\end{equation*}
The outer sum runs over $1\le |\vec n|\le N$ and all ordered
positive block lengths satisfying $n_1+\cdots+n_{|\vec n|}=N$.

{ For} the two limiting cases, we obtain
\begin{equation*}
 \pi_{\theta=0}(\svec)=\sum_{i=1}^{L} p_i\delta[\svec=i^N],\qquad
 \pi_{\theta=\infty}(\svec)=\prod_{j=1}^Np_{s_j}.
\end{equation*}
At $\theta=0$, all gates carry the same sampled label. At
$\theta=\infty$, the labels are sampled independently, as in
qDRIFT~\cite{Campbell2019}. For fixed \(N\) and \(t\), varying \(\theta\) changes the correlations among the sampled gate labels while preserving the marginal label probabilities \(p_i\) at every gate position. Each { sampled} circuit contains \(N\) elementary gates, each with evolution parameter \(\lambda t/N\).
Furthermore, the rational continuation
$\Gamma(\theta)/\Gamma(\theta+N)=1/\prod_{j=0}^{N-1}(\theta+j)$
at \(N=r\) recovers the single-round qSHIFT coefficients in Eq.~\eqref{eq:full} as \(\pi_{-N}(\svec)\). 

We { now} construct the sequence coefficients as a signed combination \(c_{\svec}=\sum_{k=0}^{K-1}\beta_k\pi_{\theta_k}(\svec)\), where the real weights \(\beta_k\), indexed by \(k=0,\ldots,K-1\), combine \(K\) sampling distributions with nonnegative parameters \(\theta_k\), including the limiting distributions. For an ordered word \(\omegavec\), the coefficient of \(\ad_{\omegavec}(\mathcal Q)\) in the resulting ensemble is \(\sum_{\svec\in\mathcal S_N}c_{\svec}B_{\omegavec,\svec}\), after extracting the common time factor \((i\lambda t/N)^{|\omegavec|}\) from Eq.~\eqref{eq:circuittaylor}. Substituting the combination above and interchanging the finite sums gives
\begin{equation*}
 \sum_{\svec\in\mathcal S_N}c_{\svec}B_{\omegavec,\svec}
 =\sum_{k=0}^{K-1}\beta_k\left[\sum_{\svec\in\mathcal S_N}\pi_{\theta_k}(\svec)B_{\omegavec,\svec}\right].
\end{equation*}
The inner sum is the average of the circuit Taylor coefficient \(B_{\omegavec,\svec}\), defined in Eq.~\eqref{eq:B}, under a single sampling distribution. We denote this average by \(f_{\omegavec}(\theta)=\sum_{\svec\in\mathcal S_N}\pi_\theta(\svec)B_{\omegavec,\svec}\) and call it the moment associated with \(\omegavec\). The matching conditions in Eq.~\eqref{eq:auxiliary-matching} become \(\sum_{k=0}^{K-1}\beta_k f_{\omegavec}(\theta_k)=T_{\omegavec}\) for \(0\le|\omegavec|\le r\).

The matching targets are obtained by evaluating the rational continuation of the moment functions at \(\theta=-N\). At this value, the continued coefficients \(\pi_{-N}\) recover the single-round qSHIFT solution, which reproduces the ideal Taylor coefficients through order \(N\), as verified in Appendix~\ref{app:reference-moment-targets}. Thus, for \(N=r+a\), order-\(r\) matching requires
\begin{equation}
\begin{aligned}
 \sum_{k=0}^{K-1}\beta_k f_{\omegavec}(\theta_k)
 &=f_{\omegavec}(-N)=T_{\omegavec}, ~~0\le|\omegavec|\le r.
\end{aligned}
\label{eq:auxiliary-reference-moment-matching}
\end{equation}
Moments above order \(r\) remain unconstrained, providing freedom to reduce the sampling overhead. { The value \(\theta=-N\) defines the targets only and circuits are sampled from the nonnegative distributions at the chosen nodes \(\theta_k\ge0\) including the limiting distributions.}

\section{Moment matching by rational interpolation}\label{sec:rational-interpolation}
In this section, we establish the existence and uniqueness of the combination weights \(\beta_k\) for any fixed admissible set of interpolation nodes \(\theta_k\). We first show that all required moment functions belong to a common \(r\)-dimensional rational-function space. We then derive the unique weights that reproduce the target moments, thereby ensuring order-\(r\) matching. The choice of nodes to control sampling overhead is addressed in Section~\ref{sec:sampling-variance}.

The moment-space reduction below allows us to enforce these matching conditions through an \(r\)-dimensional interpolation problem without solving directly for all \(L^N\) sequence coefficients.

\begin{lemma}[Moment-space reduction]\label{lem:moment}
For every ordered word $\omegavec$ with $|\omegavec|\le r$, the moment $f_{\omegavec}(\theta)$ defined above satisfies
\begin{equation*}
 f_{\omegavec}\in\R_r
 =\operatorname{span}\left\{1,\frac1{\theta+1},\ldots,
 \frac1{\theta+r-1}\right\}.
\end{equation*}
This $r$-dimensional function space is independent of $L$ and $N$.
\end{lemma}
\begin{proof}
Appendix~\ref{app:moment-space-proof} proves this rational-function structure using the parameterized composition identities of Lemma~\ref{lem:finite}.
\end{proof}

{ Next, we} select $r$ distinct nonnegative parameter values $\theta_k$, allowing the limiting value $\infty$, at which to evaluate the moment functions $f_{\omegavec}(\theta)$. We call these parameter values interpolation nodes. Each node $\theta_k$ specifies a sampling distribution $\pi_{\theta_k}$, and its real weight $\beta_k$ determines that distribution's contribution to the signed ensemble. Evaluation at the node $\infty$ means taking the limit as $\theta\to\infty$. We choose the weights so that the combined moments reproduce evaluation at $-N$. 

Since $\R_r$ has dimension $r$, it is sufficient to impose the following $r$ equations.

\begin{theorem}[Auxiliary gate sampling coefficients]\label{thm:feasible}
Choose distinct nodes $0\le\theta_0<\cdots<\theta_{r-2}<\theta_{r-1}=\infty$.
There are unique real weights satisfying
\begin{equation}
\begin{aligned}
 &\sum_{k=0}^{r-1}\beta_k=1,\\
 &\sum_{k=0}^{r-1}\frac{\beta_k}{\theta_k+j}=\frac1{j-N}
 \quad(1\le j<r),
 \end{aligned}
\label{eq:betasystem}
\end{equation}
The coefficients
\begin{equation}
 c_{\svec}
 =\sum_{k=0}^{r-1}\beta_k\pi_{\theta_k}(\svec),
 \label{eq:optimized}
\end{equation}
reproduce the ideal Taylor coefficients through degree \(r\). Terms of higher degree may differ and contribute to the simulation bias.
\end{theorem}
\begin{proof}
We first establish existence and uniqueness. Define
\begin{equation}
D\left(\theta\right)=\prod_{j=1}^{r-1}\left(\theta+j\right)
=\frac{\Gamma\left(\theta+r\right)}{\Gamma\left(\theta+1\right)}.
\label{eq:interpolation-denominator}
\end{equation}
Every \(f\in\R_r\) can be written as \(f(\theta)=Q(\theta)/D(\theta)\), where \(\deg Q\le r-1\). Since {\(D(\theta)\)} is monic of degree \(r-1\), \(f(\infty)\) equals the coefficient of \(\theta^{r-1}\) in {\(Q(\theta)\)}. After subtracting \(f(\infty)\theta^{r-1}\), the remaining polynomial has degree at most \(r-2\) and is uniquely determined by its values at the \(r-1\) distinct finite nodes. This reconstruction is linear in the node values. Consequently, there are unique real weights \(\beta_k\), independent of \(f\), such that the following identity holds for every \(f\in\R_r\):
\begin{equation}
f(-N)=\sum_{k=0}^{r-1}\beta_k f(\theta_k).
\label{eq:node-evaluation-representation}
\end{equation}
Applying Eq.~\eqref{eq:node-evaluation-representation} to the basis functions \(1\) and \(1/(\theta+j)\)~( \(1\le j<r\)) gives Eq.~\eqref{eq:betasystem}. 
Conversely, Eq.~\eqref{eq:betasystem} implies Eq.~\eqref{eq:node-evaluation-representation} by linearity. This proves existence and uniqueness of the weights in Eq.~\eqref{eq:betasystem}.

To obtain the weights explicitly, we write the polynomial \(Q(\theta)=D(\theta)f(\theta)\) as
\begin{equation*}
\begin{aligned}
Q\left(\theta\right)
 &=f\left(\infty\right)\prod_{\ell=0}^{r-2}\left(\theta-\theta_\ell\right)\\
 &\quad+\sum_{k=0}^{r-2}D\left(\theta_k\right)f\left(\theta_k\right)
 \prod_{\substack{0\le\ell<r-1\\\ell\ne k}}
 \frac{\theta-\theta_\ell}{\theta_k-\theta_\ell}.
\end{aligned}
\end{equation*}
The right side has the same coefficient of \(\theta^{r-1}\) and the same values at all finite nodes as \(Q\), so the preceding uniqueness argument verifies the formula. 

Since \(N\ge r\) and { \(D(-N)=\prod_{j=1}^{r-1}(j-N)\ne0\), thus evaluating \(Q(-N)/D(-N)\) } gives
\begin{equation}
\begin{aligned}
 \beta_k&=\frac{D\left(\theta_k\right)}{D\left(-N\right)}
 \prod_{\substack{0\le\ell<r-1\\\ell\ne k}}
 \frac{-N-\theta_\ell}{\theta_k-\theta_\ell},\quad (k<r-1),\\
 \beta_{r-1}&=\frac{\prod_{\ell=0}^{r-2}\left(-N-\theta_\ell\right)}{D\left(-N\right)}.
\end{aligned}
\label{eq:betaclosed}
\end{equation}

Finally, we verify the moment-matching conditions. By Lemma~\ref{lem:moment}, Eq.~\eqref{eq:node-evaluation-representation} applies to every required moment function \(f_{\omegavec}\). Substituting Eq.~\eqref{eq:optimized} into the matching conditions gives \(\sum_{\svec\in\mathcal S_N}c_{\svec}B_{\omegavec,\svec}=\sum_{k=0}^{r-1}\beta_k f_{\omegavec}(\theta_k)=f_{\omegavec}(-N)=T_{\omegavec}\), where the final equality is Eq.~\eqref{eq:auxiliary-reference-moment-matching}. Thus{,} all matching conditions through order \(r\) hold.
\end{proof}

For fixed interpolation nodes, the weights \(\beta_k\) depend only on \(r\), \(N\), and \(\{\theta_k\}\), and they are independent of the Hamiltonian coefficients \(h_i\) and operators \(H_i\). The dependence on the normalized weights \(p_i\) remains in the sampling distributions \(\pi_{\theta_k}\), and hence in the sequence coefficients \(c_{\svec}\).

\section{Circuit sampling-variance}\label{sec:sampling-variance}
{ In this section,} we choose the interpolation nodes to control the inverse average sign \(Z\) and the sampling bound established in Sec.~\ref{sec:single-sampling}. { Note that} the identity in Eq.~\eqref{eq:average-sign-normalization} applies to the new normalized coefficients as well.
Using Eq.~\eqref{eq:optimized} and the normalization of each \(\pi_{\theta_k}\), the triangle inequality gives
\begin{equation}
\begin{aligned}
 Z&=\sum_{\svec\in\mathcal S_N}\left|\sum_{k=0}^{r-1}\beta_k\pi_{\theta_k}(\svec)\right|{,}\\
 &\le\sum_{k=0}^{r-1}|\beta_k|\sum_{\svec\in\mathcal S_N}\pi_{\theta_k}(\svec)
 =\sum_{k=0}^{r-1}|\beta_k|.
\end{aligned}
 \label{eq:component-bound-inverse-average-sign}
\end{equation}
{ Thus, \(\sum_{k=0}^{r-1}|\beta_k|\) bounds the inverse average sign and its square controls the full sampling bound in Eq.~\eqref{eq:general-circuit-sampling-bound}.} We first minimize this upper bound for a fixed lower bound \(d\ge0\) with nodes in \([d,\infty]\) and exact reproduction of \(f(-N)\) for every \(f\in\R_r\). We then choose a positive lower bound \(d\), so that this same order-\(r\) formula has bounded sampling overhead and a controlled finite-time bias.

Our objective here is to minimize the computable upper bound \(S=\sum_{k=0}^{r-1}|\beta_k|\) on the inverse average sign \(Z\). To certify that a node choice minimizes \(S\), we seek a lower bound on \(S\) that holds for every choice of nodes and weights satisfying the matching conditions. A function \(F\in\R_r\) with \(|F(\theta)|\le1\) on \([d,\infty]\) provides such a bound{. Applying} the matching conditions and the triangle inequality gives
\begin{equation}
 |F(-N)|=\left|\sum_{k=0}^{r-1}\beta_k F(\theta_k)\right|
 \le\sum_{k=0}^{r-1}|\beta_k|=S.
 \label{eq:bounded-function-extrapolation-bound}
\end{equation}
{ Note that nodes satisfying \(F(\theta_k)=\operatorname{sgn}(\beta_k)\) at every node saturate the inequality in Eq.~\eqref{eq:bounded-function-extrapolation-bound}, and therefore minimize \(S\) among all choices of nodes in \([d,\infty]\) and weights that reproduce \(f(-N)\) for every \(f\in\R_r\).}

We seek a rational analogue of the Chebyshev polynomial. Let \(n=r-1\) then our function \(F\) belongs to \(\R_r\), the span of the constant function and the simple-pole functions \((\theta+j)^{-1}\), \(1\le j\le n\) with fixed poles at \(-1,\ldots,-n\). We require \(|F(\theta)|\le1\) throughout \([d,\infty]\) and seek \(n+1\) nodes at which \(F\) attains its extremal values, including the endpoints \(d\) and \(\infty\). The Chebyshev polynomial \(T_n\) has the corresponding properties in the polynomial setting. It belongs to the space of polynomials of degree at most \(n\), satisfies \(|T_n(x)|\le1\) throughout \([-1,1]\), and attains its extremal values at the \(n+1\) Lobatto nodes \(x_k=\cos(k\pi/n)\), \(0\le k\le n\), including the endpoints \(-1\) and \(1\).

The interpolation analogy follows from using these extremal points as nodes. Chebyshev--Lobatto interpolation reconstructs a polynomial of degree at most \(n\) from its values at the extrema of \(T_n(x)\) { as our construction determines a rational function from its values at the extrema of \(F(\theta)\).} For every polynomial of degree at most \(n\), evaluating its Chebyshev--Lobatto interpolant at an exterior point reproduces the polynomial value there. Analogously, evaluating our rational interpolant at \(-N\) gives \(f(-N)=\sum_{k=0}^{r-1}\beta_k f(\theta_k)\), an identity that holds for every \(f\in\R_r\). The following theorem gives the nodes and the resulting optimal component bound.

\begin{theorem}[Optimal component bound for a fixed node interval]\label{thm:mass}
For every $L$, every choice of probabilities \(p_1,\ldots,p_L\), $N\ge r\ge2$,
and $d\ge0$, choose $\theta_0=d$, $\theta_{r-1}=\infty$, and
the interior nodes from
\begin{equation}
 \sum_{j=1}^{r-1}\arctan
 \sqrt{\frac{\theta_k-d}{j+d}}=\frac{k\pi}{2},
 \qquad 1\le k<r-1.
 \label{eq:shiftednodes}
\end{equation}
The weights of Theorem~\ref{thm:feasible} satisfy
\begin{equation}
\begin{aligned}
 1\le Z&\le S_{r,N}(d)=\sum_{k=0}^{r-1}|\beta_k|{,}\\
 S_{r,N}(d)&=\frac{P_{r,N}(d)+P_{r,N}(d)^{-1}}2,\\
 P_{r,N}(d)&=\prod_{j=1}^{r-1}
 \frac{\sqrt{N+d}+\sqrt{j+d}}{\sqrt{N+d}-\sqrt{j+d}}.
\end{aligned}
 \label{eq:mass}
\end{equation}
The value of \(S_{r,N}(d)\) is minimal among finite weighted sums of node values that reproduce \(f(-N)\) for every \(f\in\R_r\), with nodes in \([d,\infty]\) and real weights.
\end{theorem}
\begin{proof}
{ With \(n=r-1\),} sign counting in Eq.~\eqref{eq:betaclosed} gives \(\sgn\beta_k=(-1)^{n-k}\) for ordered nodes with \(\theta_0=d\) and \(\theta_n=\infty\). { Therefore, we} seek a function \(F_n\in\R_r\) that is bounded in magnitude by one on \([d,\infty]\) and takes these alternating signs at the nodes.

For \(\theta\ge d\), each denominator factor satisfies \(\theta+j=|\sqrt{j+d}+i\sqrt{\theta-d}|^2\). The argument of the complex factor is \(\arctan\sqrt{(\theta-d)/(j+d)}\). Adding twice these arguments suggests the analogue of the Chebyshev cosine representation,
\begin{equation}
 F_n(\theta)=(-1)^n\cos\left(
 2\sum_{j=1}^n\arctan\sqrt{\frac{\theta-d}{j+d}}\right),
 \qquad \theta\ge d.
\label{eq:rational-chebyshev-function}
\end{equation}
To verify that this function belongs to \(\R_r\), define
\begin{equation}
\begin{aligned}
 R_n(\theta)=\frac{(-1)^n}{2}\Bigg(
 &\prod_{j=1}^n\left(\sqrt{j+d}+i\sqrt{\theta-d}\right)^2{,}\\
 +&\prod_{j=1}^n\left(\sqrt{j+d}-i\sqrt{\theta-d}\right)^2
 \Bigg).
\end{aligned}
 \label{eq:Rpoly}
\end{equation}
{ Since the odd powers of \(\sqrt{\theta-d}\) {cancel, the remaining expression is} a real polynomial of degree at most \(n\)}. Dividing by \(D(\theta)\) from Eq.~\eqref{eq:interpolation-denominator} gives Eq.~\eqref{eq:rational-chebyshev-function} on \([d,\infty)\). Hence {\(F_n(\theta)=R_n(\theta)/D(\theta)\)} belongs to \(\R_r\). {This} rational expression also defines its value at \(-N\).

The cosine representation gives \(|F_n(\theta)|\le1\), \(F_n(d)=(-1)^n\) and \(F_n(\infty)=1\). Its phase increases continuously and strictly monotonically from \(0\) to \(n\pi\). Choosing the nodes where the phase equals \(k\pi\) gives Eq.~\eqref{eq:shiftednodes}, with unique interior nodes and \(F_n(\theta_k)=(-1)^{n-k}=\sgn\beta_k\). { Therefore, the interpolation identity yields
\begin{equation*}
 F_n(-N)=\sum_{k=0}^n\beta_kF_n(\theta_k)
        =\sum_{k=0}^n|\beta_k|=S_{r,N}(d),
\end{equation*}
and our construction attains the lower bound in Eq.~\eqref{eq:bounded-function-extrapolation-bound}.}

It remains to evaluate \(F_n(-N)\). Let
\begin{equation*}
\begin{aligned}
 U_n&=\prod_{j=1}^n\left(\sqrt{j+d}+\sqrt{N+d}\right),\\
 V_n&=\prod_{j=1}^n\left(\sqrt{j+d}-\sqrt{N+d}\right).
\end{aligned}
\end{equation*}
{ Then, observe that \(U_nV_n=D(-N)\) and \(U_n/V_n=(-1)^nP_{r,N}(d)\). Eq.~\eqref{eq:Rpoly} }gives
\begin{equation*}
 F_n(-N)=\frac{(-1)^n}{2}
 \left(\frac{U_n}{V_n}+\frac{V_n}{U_n}\right)
 =\frac{P_{r,N}(d)+P_{r,N}(d)^{-1}}2.
\end{equation*}
Together with \(Z\ge|\sum_{\svec\in\mathcal S_N}c_{\svec}|=1\) and Eq.~\eqref{eq:component-bound-inverse-average-sign}, this proves Eq.~\eqref{eq:mass}.
\end{proof}

For the order-\(r\) formula, we now choose the lower bound \(d\) of the node interval \([d,\infty]\) as
\begin{equation}
 d=\frac{N}{9(r-1)^2},\qquad N\ge9(r-1)^3,\qquad r\ge2.
 \label{eq:shiftchoice}
\end{equation}
The finite nodes in Theorem~\ref{thm:mass} lie at or above \(d\), so this positive choice of \(d\) makes them all strictly positive. The corresponding nodes and weights are given by Eqs.~\eqref{eq:shiftednodes} and \eqref{eq:betaclosed}.

\begin{corollary}[Bounded sampling overhead]\label{cor:variance}
For the nodes of Theorem~\ref{thm:mass} with Eq.~\eqref{eq:shiftchoice}, write \(S=S_{r,N}(d)=\sum_{k=0}^{r-1}|\beta_k|\). Then
\begin{equation}
 Z^2\le S_{r,N}(d)^2\le\cosh^2(4/3).
 \label{eq:varbound}
\end{equation}
The constant is independent of \(r,N,L\) and the Hamiltonian weights.
\end{corollary}
\begin{proof}
{ Let us write \(v=\log P_{r,N}(d)\) and \(n=r-1\), then} the inequality \(\operatorname{artanh}x\le x/\sqrt{1-x^2}\) gives
\begin{equation*}
 v=2\sum_{j=1}^{n}\operatorname{artanh}\sqrt{\frac{j+d}{N+d}}
 \le2n\sqrt{\frac{d+n}{N-n}}.
\end{equation*}
Substituting \(d=N/(9n^2)\) from Eq.~\eqref{eq:shiftchoice} and using \(N\ge9n^3\) and \(N-n\ge N/2\), we obtain
\begin{equation*}
 v^2\le\frac{8n^2d}{N}+\frac{8n^3}{N}
 \le\frac{16}{9}.
\end{equation*}
{ Eq.~\eqref{eq:mass} gives} \(S_{r,N}(d)=\cosh v\le\cosh(4/3)\), proving the claim.
\end{proof}
{ We emphasize that the node construction} depends only on \(r\) and \(N\), and requires no information about the Hamiltonian. { This implies that together with Section~\ref{sec:rational-interpolation} for fixed \(N\) and \(r\), both the nodes \(\theta_k\) and the combination weights \(\beta_k\) can be precomputed once and reused across different Hamiltonians.}


\section{Bias bound}\label{sec:bias}

The matching conditions reproduce the ideal Taylor coefficients through degree \(r\) in time. We now bound the remaining bias arising from terms beyond order \(r\) in the Eq.~\eqref{eq:circuittaylor}.

To obtain this bound, we use the finite expansion in Eq.~\eqref{eq:finiteexpansion} of Appendix~\ref{app:shiftedbias}. At fixed time \(t\), we expand the evolution map about the ideal reference distribution in powers of the difference between the sampled and reference distributions. The zeroth-order term is the ideal evolution and \(q\) denotes the order in this difference. We truncate this expansion at degree \(2r-1\) to obtain an averaged remainder of order \(\mathcal{O}(N^{-r})\) at fixed \(r\) and \(t\). For our node choice, the remainder estimate in Appendix~\ref{app:shiftedbias} establishes this scaling using derivatives of order \(2r\).

For the retained terms, Lemma~\ref{lem:moments} shows that the degree-\(q\) term depends on \(\theta\) through a linear combination of \(1\) and \(1/(\theta+j)\), with integer indices \(1\le j<q\). The constant term and the reciprocal terms with \(j<r\) are reproduced exactly at \(-N\), so matching cancels the terms with \(q\le r\). For \(r<q\le2r-1\), only the reciprocal terms with \(r\le j<q\) can contribute to the remaining bias. {Remark that their weighted node sums need not equal their values at \(-N\). Following argument bounds these differences.

The remainder includes all contributions beyond degree \(2r-1\) and is bounded as a whole. For our node choice and fixed \(r\) and \(t\), both the bias from the retained terms with \(r<q\le2r-1\) and the averaged remainder after truncation at degree \(2r-1\) are bounded by \(\mathcal{O}(N^{-r})\) and their sum gives an \(\mathcal{O}(N^{-r})\) bound on the full bias as well (Lemma~\ref{lem:poleresidual}). Theorem~\ref{thm:shiftedbias} makes the dependence on \(r\) and \(\tau=\lambda\Lambda t\) explicit for every \(\tau\ge0\).}

For a nonzero observable, we denote the normalized bias at dimensionless time \(\tau\) by
\begin{equation}
 B(\tau)=\frac{\left|\langle\mathcal Q(t)\rangle_{\mathrm{qSHIFT}^{+}}-\langle\mathcal Q(t)\rangle_{\mathrm{ideal}}\right|}{\norm{\mathcal Q}}.
 \label{eq:normalized-bias-definition}
\end{equation}
Here, \(t\) is the corresponding physical time, and \(\varepsilon\) denotes the  {target precision for the normalized bias}, so the requirement is \(B(\tau)\le\varepsilon\).

\begin{lemma}[Residual of an unmatched pole]\label{lem:poleresidual}
Use the nodes and weights of Theorem~\ref{thm:mass} with \(d>0\).
For a function finite at the nodes and at $-N$, define
\begin{equation}
 \mathcal E(f)=\sum_{k=0}^{r-1}\beta_kf(\theta_k)-f(-N).
\label{eq:interpolation-error-functional}
\end{equation}
For an integer $j$ with $r\le j<N$,
\begin{equation}
 \mathcal E\left(\frac1{\theta+j}\right)
 =\frac{\beta_{r-1}}{N-j}
 \frac{\Gamma(j)}{\Gamma(j-r+1)}
 \prod_{k=0}^{r-2}\frac1{j+\theta_k}.
 \label{eq:poleresidual}
\end{equation}
Suppose all finite nodes satisfy \(\theta_k\ge d\), and consider integers \(r\le j<q\). If \(q\le N/2\), then \(N-j\ge N/2\), and hence
\begin{equation}
 \left|\mathcal E\left(\frac1{\theta+j}\right)\right|
 \le\frac{2S_{r,N}(d)q^{r-1}}{Nd^{r-1}}.
 \label{eq:positivepoleresidual}
\end{equation}
\end{lemma}
\begin{proof}
Let \(D(\theta)=\prod_{\ell=1}^{r-1}(\theta+\ell)\), and let \(Q_j\) be the polynomial of degree at most \(r-2\) that interpolates \(D(\theta)/(\theta+j)\) at the \(r-1\) finite nodes. The polynomial \(D(\theta)-(\theta+j)Q_j(\theta)\) has degree at most \(r-1\) and vanishes at each finite node. It is therefore a constant multiple of \(\prod_{k=0}^{r-2}(\theta-\theta_k)\). Evaluating at \(\theta=-j\) determines the constant and gives
\begin{equation}
 D(\theta)-(\theta+j)Q_j(\theta)
 =\frac{D(-j)}{\prod_{k=0}^{r-2}(-j-\theta_k)}
  \prod_{k=0}^{r-2}(\theta-\theta_k).
\label{eq:reciprocal-interpolation-identity}
\end{equation}
The rational function \(Q_j(\theta)/D(\theta)\) belongs to \(\R_r\) and agrees with \(1/(\theta+j)\) at every node, including infinity, where both vanish. Exact reproduction of \(Q_j(\theta)/D(\theta)\) by Eq.~\eqref{eq:node-evaluation-representation} therefore yields
\begin{equation}
 \mathcal E\left(\frac1{\theta+j}\right)
 =\frac{Q_j(-N)}{D(-N)}-\frac1{j-N}.
 \label{eq:residual-from-reproduced-rational-interpolant}
\end{equation}
Evaluate Eq.~\eqref{eq:reciprocal-interpolation-identity} at \(-N\) and substitute into Eq.~\eqref{eq:residual-from-reproduced-rational-interpolant}. Using \(\beta_{r-1}=\prod_{k=0}^{r-2}(-N-\theta_k)/D(-N)\) from Eq.~\eqref{eq:betaclosed} and \(D(-j)=(-1)^{r-1}\Gamma(j)/\Gamma(j-r+1)\) gives Eq.~\eqref{eq:poleresidual}.

For the bound, \(\theta_k\ge d>0\) and \(r\le j<q\le N/2\) imply
\begin{equation*}
 \begin{aligned}
 \prod_{k=0}^{r-2}\frac1{j+\theta_k}&\le d^{-(r-1)},\\
 \frac{\Gamma(j)}{\Gamma(j-r+1)}
 &=\prod_{\ell=1}^{r-1}(j-\ell)\le q^{r-1},
 \end{aligned}
\end{equation*}
The formula for \(\beta_{r-1}\) shows that it is positive, and Theorem~\ref{thm:mass} gives \(\beta_{r-1}\le\sum_k|\beta_k|=S_{r,N}(d)\). Applying these estimates to Eq.~\eqref{eq:poleresidual} proves Eq.~\eqref{eq:positivepoleresidual}.
\end{proof}
Substituting \(d=N/[9(r-1)^2]\) from Eq.~\eqref{eq:shiftchoice} gives
\begin{equation*}
 \frac1{Nd^{r-1}}=\frac{[9(r-1)^2]^{r-1}}{N^r}.
\end{equation*}
Together with \(S_{r,N}(d)\le\cosh(4/3)\) from Eq.~\eqref{eq:varbound}, this gives the following consequence of Lemma~\ref{lem:poleresidual}. 

For fixed \(r\) and \(r\le j<q\le2r-1\), the difference between the weighted node sum \(\sum_{k=0}^{r-1}\beta_k/(\theta_k+j)\) and the value \(1/(j-N)\) at \(\theta=-N\) is \(\mathcal{O}(N^{-r})\). The contribution from the node \(\theta_{r-1}=\infty\) vanishes because \(\lim_{\theta\to\infty}1/(\theta+j)=0\).

\begin{theorem}[Bias bound with explicit order dependence]\label{thm:shiftedbias}
Let \(r\ge2\), \(N=r+a\ge9(r-1)^3\), and \(d=N/[9(r-1)^2]\). Use the nodes and weights in Eqs.~\eqref{eq:shiftednodes} and \eqref{eq:betaclosed}. There is a universal constant \(C\ge1\) such that, for every \(\tau\ge0\),
\begin{equation}
 B(\tau)\le\left(\frac{Cr^2}{N}\right)^r
 \begin{cases}
 \tau^{r+1},&0\le\tau\le1,\\
 \tau^{2r},&\tau\ge1.
 \end{cases}
 \label{eq:shiftedbias}
\end{equation}
The constant \(C\) is independent of \(r,N,L,\tau\), the coefficients \(h_i\), and the operators \(H_i\).
\end{theorem}
\begin{proof}
Evaluate the finite expansion through degree \(2r-1\) in Eq.~\eqref{eq:finiteexpansion} of Appendix~\ref{app:shiftedbias} at each node \(\theta_k\), multiply by \(\beta_k\), and sum over \(k=0,\ldots,r-1\). Because the weighted node values reproduce \(f(-N)\) for every \(f\in\R_r\), the terms through degree \(r\) cancel. The unmatched-pole bound in Eq.~\eqref{eq:positivepoleresidual} controls the remaining polynomial terms. Every node lies in \([d,\infty]\), so the same remainder estimate applies to all components. Denote the universal constant in Proposition~\ref{prop:unitarybias} by \(C_0\ge1\) { then it} gives
\begin{equation}
\begin{aligned}
 B(\tau)&\le\frac{2S_{r,N}(d)}{Nd^{r-1}}
 \sum_{q=r+1}^{2r-1}\frac{q^{r+1}(C_0\tau)^q}{\Gamma(q+1)}{,}\\
 &\quad+S_{r,N}(d)\left[C_0\tau^2\left(\frac1N+\frac1{d+1}\right)\right]^r,
\end{aligned}
 \label{eq:shifted-bias-intermediate-bound}
\end{equation}
The first term on the right-hand side bounds the contributions of degrees \(r+1\le q\le2r-1\) that remain after cancellation by the weights \(\beta_k\). The second term bounds the averaged remainder after truncation at degree \(2r-1\), including all contributions beyond that degree. The factor \(S_{r,N}(d)=\sum_k|\beta_k|\) accounts for combining the component bounds with these signed weights.

{ Since for \(q\ge r+1\), 
\begin{equation*}
 \frac{q^{r+1}}{\Gamma(q+1)}\le e^q q^{r+1-q}\le e^q,
\end{equation*}
and
\begin{equation*}
 \frac1N+\frac1{d+1}\le\frac{1+9(r-1)^2}{N}
 \le\frac{9r^2}{N},
\end{equation*}
the sum in Eq.~\eqref{eq:shifted-bias-intermediate-bound} {is bounded} by \(r(C_1\tau)^{2r}\) with $C_1=eC_0$ for \(\tau\ge1\). Substituting \(d=N/[9(r-1)^2]\) gives
\begin{equation}
\begin{aligned}
 &\frac{2S_{r,N}(d)r(C_1\tau)^{2r}}{Nd^{r-1}}{,}\\
=&\frac{2S_{r,N}(d)r[9(r-1)^2]^{r-1}(C_1\tau)^{2r}}{N^r}{,}\\
 &\le\left(\frac{C_2r^2\tau^2}{N}\right)^r.
\end{aligned}
 \label{eq:explicitpolynomialconstant}
\end{equation}
with \(C_2=18\cosh(4/3)C_1^2\). {Both \(C_1\) and \(C_2\) are universal constants independent of \(r,N,\tau\) and the Hamiltonian}}. The last inequality uses \(S_{r,N}(d)\le\cosh(4/3)\) and the definition of \(C_2\). Therefore, the remainder is at most \(\cosh(4/3)(9C_0r^2\tau^2/N)^r\), which is also bounded by \((C_2r^2\tau^2/N)^r\).

{ For \(0\le\tau\le1\), we use \(\tau^q\le\tau^{r+1}\) for \(r+1\le q\le2r-1\). The sum is then at most \(rC_1^{2r}\tau^{r+1}\). Applying the same prefactor estimate as in Eq.~\eqref{eq:explicitpolynomialconstant} bounds the retained contribution by \((C_2r^2/N)^r\tau^{r+1}\). The remainder is at most \((C_2r^2/N)^r\tau^{2r}\) since \(2r\ge r+1\).} 

In both time regimes, the two contributions together are at most twice the corresponding bound with \(C_2\). Choosing the fixed universal constant \(C=2C_2\) in the theorem absorbs this factor because \(2\le2^r\), and it proves Eq.~\eqref{eq:shiftedbias}.
\end{proof}
{For fixed \(r\), the gate complexity \(N_{\mathrm{qSHIFT}^{+}}=N=r+a\), the sufficient number of elementary gates per sampled circuit to achieve normalized bias at most \(\varepsilon\) for any \(\varepsilon>0\) and every \(\tau\ge0\) is}
\begin{equation*}
 N_{\mathrm{qSHIFT}^{+}}=\mathcal{O}\left(
 r^3+r^2\max\{1,\tau^2\}\varepsilon^{-\frac1r}\right).
\end{equation*}

\begin{corollary}[Quadratic-time single-round simulation]\label{cor:quadratic}
For any \(t\ge0\) and  {target precision for the normalized bias} \(\varepsilon>0\), let \(\ell_\varepsilon=\log(e+\varepsilon^{-1})\) and choose \(r=\max\{2,\lceil\ell_\varepsilon/\log 2\rceil\}\). Let \(C\) be the universal constant in Theorem~\ref{thm:shiftedbias}. Choose the number of elementary gates per sampled circuit to be \(N=\lceil9r^3+2Cr^2\max\{1,\tau^2\}\rceil\). This choice guarantees normalized bias at most \(\varepsilon\) and the resource bounds
\begin{equation}
\begin{aligned}
 N_{\mathrm{qSHIFT}^{+}}
 &=\mathcal{O}\left(
 (\lambda\Lambda t)^2\ell_\varepsilon^2+\ell_\varepsilon^3\right),\\
 Z^2&\le\left(S_{r,N}(d)\right)^2\le \cosh^2(4/3).
\end{aligned}
 \label{eq:quadraticresources}
\end{equation}
With exact circuit expectations, let \(n_{\rm samp}\) count independent sampled circuits. {For any \(\varepsilon_{\rm stat}>0\), statistical error at most} \(\varepsilon_{\rm stat}\norm{\mathcal Q}\) about the \qshiftplus{} ensemble average can be achieved with circuit sampling complexity
\begin{equation}
 n_{\rm samp}^{\mathrm{qSHIFT}^{+}}
 =\mathcal{O}\left(\max\{1,\varepsilon_{\rm stat}^{-2}\}\right).
 \label{eq:auxcircuitsamplingcomplexity}
\end{equation}
\end{corollary}
\begin{proof}
For every \(\varepsilon>0\), the choice \(r=\max\{2,\lceil\ell_\varepsilon/\log2\rceil\}\) satisfies \(r=\Theta(\ell_\varepsilon)\) and \(2^{-r}\le(e+\varepsilon^{-1})^{-1}<\varepsilon\). The chosen  {gate complexity} satisfies \(N\ge9(r-1)^3\) and \(N\ge2Cr^2\max\{1,\tau^2\}\). Theorem~\ref{thm:shiftedbias} gives bias at most \(2^{-r}\) in both time regimes. {For} \(\tau\le1\), use \(\tau^{r+1}\le1\), and for \(\tau\ge1\), use the \(\tau^{2r}\) branch. Since \(r\ge2\), the additional \(r^2\) cost at short times is absorbed by \(r^3\), yielding Eq.~\eqref{eq:quadraticresources}. Eq~\eqref{eq:varbound} gives bounded overhead.

For the sampling,  {sample} $k$ with probability
$|\beta_k|/S_{r,N}(d)$, then  {sample} $\svec$ from
$\pi_{\theta_k}$ and weight its exact expectation by
$S_{r,N}(d)\sgn(\beta_k)$.
The weighted value has the \qshiftplus{} mean. Since
$|\langle\mathcal Q(t)\rangle_{\svec}|\le\norm{\mathcal Q}$,
\begin{equation}
 \begin{aligned}
 &\Var_{k,\svec}\left(
 S_{r,N}(d)\sgn(\beta_k)\langle\mathcal Q(t)\rangle_{\svec}
 \right){,}\\
 &\quad\le\left(S_{r,N}(d)\right)^2\norm{\mathcal Q}^2
 \le \cosh^2(4/3)\norm{\mathcal Q}^2.
 \end{aligned}
 \label{eq:componentsampling}
\end{equation}
Averaging \(n_{\rm samp}\) independent samples divides this variance by \(n_{\rm samp}\). For every \(\varepsilon_{\rm stat}>0\), choose \(n_{\rm samp}=\max\{1,\lceil\cosh^2(4/3)/\varepsilon_{\rm stat}^2\rceil\}\). This choice gives normalized root-mean-square statistical error at most \(\varepsilon_{\rm stat}\) and has the scaling in Eq.~\eqref{eq:auxcircuitsamplingcomplexity}.
\end{proof}
Eqs~\eqref{eq:quadraticresources} and \eqref{eq:auxcircuitsamplingcomplexity} give sufficient resource bounds of \(N_{\mathrm{qSHIFT}^{+}}=\mathcal{O}(\tau^2\ell_\varepsilon^2+\ell_\varepsilon^3)\) elementary gates per sampled circuit for normalized bias at most \(\varepsilon\), and \(n_{\rm samp}^{\mathrm{qSHIFT}^{+}}=\mathcal{O}(\max\{1,\varepsilon_{\rm stat}^{-2}\})\) independent sampled circuits for target statistical error at most \(\varepsilon_{\rm stat}\) about the ensemble mean, assuming exact circuit expectations. The  {gate complexity} grows quadratically in time and polylogarithmically in \(1/\varepsilon\), while the sampling bound is independent of time and  {the target precision for the bias} \(\varepsilon\).

\section{Numerical results}\label{sec:numerical-results}
{ We numerically examine the sampling overhead and bias convergence of \qshiftplus{} varying with circuit depth and the number of sampled circuits with an eight-spin one-dimensional transverse-field Ising chain with open boundaries.} We group the Hamiltonian into two terms,
\begin{equation}
\begin{aligned}
 H=JH_1&+hH_2,\\
 H_1=\sum_{i=1}^{7}Z_iZ_{i+1},&\quad
 H_2=\sum_{i=1}^{8}X_i.
\end{aligned}
 \label{eq:ising}
\end{equation}
We use \((J,h)=(1,0.1)\), giving label probabilities \(p_1=10/11\) and \(p_2=1/11\). For this decomposition, \(\lambda=1.1\), \(\Lambda=8\), and \(\tau=8.8t\).

\subsection{Sampling overhead}
We first examine how the sampling overhead changes as the circuit depth \(N=r+a\) increases at fixed matching order \(r\). For \(r=2,4,8\), we choose \(d=N/[9(r-1)^2]\) and construct the positive nodes and weights using Eqs.~\eqref{eq:shiftednodes} and \eqref{eq:betaclosed}.

\begin{figure}[t]
 \centering
 \includegraphics[width=\columnwidth]{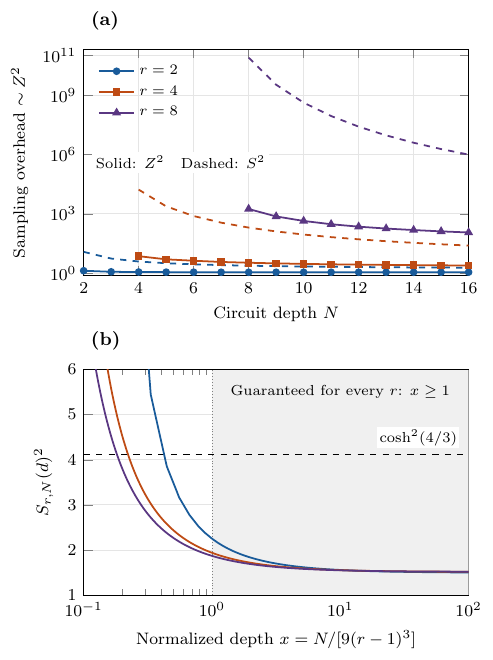}
 \caption{Sampling overhead for the positive-node construction and the Ising model in Eq.~\eqref{eq:ising}, with \(J=1\) and \(h=0.1\). (a) Exact \(Z^2\) from exhaustive sequence enumeration for \(r\le N\le16\) (solid curves), compared with the component bound \(S_{r,N}(d)^2\) (dashed curves), for \(r=2,4,8\). (b) The component bound from Eq.~\eqref{eq:mass}, plotted against \(x=N/[9(r-1)^3]\). The shaded region \(x\ge1\) is the sufficient regime for Eq.~\eqref{eq:varbound} for every \(r\). {The} horizontal dashed line marks \(\cosh^2(4/3)\). A linear vertical scale focuses on order-unity overhead. {Values} above the displayed range are omitted. Panel (a) resolves cancellations between components, while panel (b) shows a Hamiltonian-independent bound, not estimates of \(Z^2\).}
 \label{fig:isingmass}
\end{figure}

Figure~\ref{fig:isingmass}(a) compares the coefficient overhead \(Z^2\) (solid curves) with the component bound \(S_{r,N}(d)^2\) (dashed curves). We compute \(Z\) by summing the absolute values of the signed coefficients over all gate sequences. Appendix~\ref{app:massmc} provides the computational details and normalization checks.
The coefficient overhead lies substantially below the component bound in this benchmark. Contributions from different components can cancel when combined into the coefficient of the same gate sequence, whereas the bound does not account for these cancellations.

For Fig.~\ref{fig:isingmass}(b), we evaluate the analytical component bound \(S_{r,N}(d)^2\) directly from Eq.~\eqref{eq:mass}. The normalized depth \(x=N/[9(r-1)^3]\) expresses the sufficient condition \(N\ge9(r-1)^3\) as the common threshold \(x\ge1\), independently of \(r\). In the shaded region of Fig.~\ref{fig:isingmass}(b), Eq.~\eqref{eq:varbound} guarantees \(Z^2\le S_{r,N}(d)^2\le\cosh^2(4/3)\). 

\begin{figure}[!htbp]
 \centering
 \includegraphics[width=\columnwidth,height=0.58\textheight,keepaspectratio]{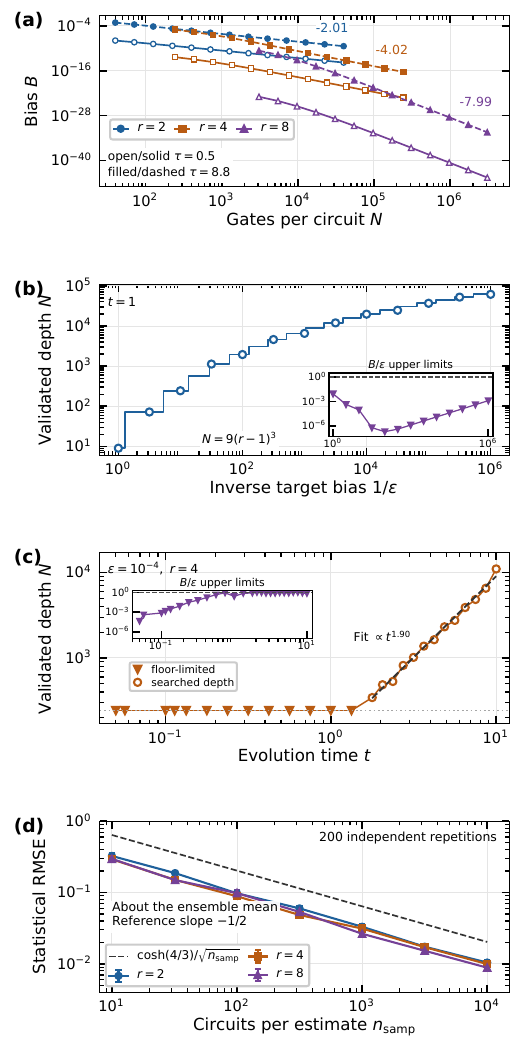}
 \caption{ {Target precision and circuit sampling for the Ising model}. (a) Bias for $r=2,4,8$ at $\tau=0.5$ ({open}, solid) and $8.8$ ({filled}, dashed).
 {At \(\tau=8.8\), direct ensemble calculations give large-\(N\) log--log slopes of bias versus circuit depth of \(-2.01\), \(-4.02\), and \(-7.99\) for \(r=2,4,8\), respectively.}
 (b) Depth versus  {inverse target precision} at $t=1$.
 {Direct ensemble calculations confirm all $13$ targets at $N=9(r-1)^3$.}
 {The}  {lower-right inset shows bias upper limits divided by $\varepsilon$ versus $1/\varepsilon$.}
 (c) Depth versus time at  {$r=4$ and $\varepsilon=10^{-4}$}.
 {Independent Monte Carlo tests validate $26$ times in $0.05\le t\le10$.}
 {The inset shows bias upper limits divided by $\varepsilon$}.
 {Filled triangles mark the depth floor $N=243$ (dotted line), and open circles mark validated depths above it. The dashed curve fits all $13$ above-floor points, giving $N\propto t^{1.90}$ for $1.78\lesssim t\le10$.}
 (d) Normalized statistical RMSE about the ensemble mean.
 {Points use $200$ repetitions, with approximate $95\%$ bootstrap intervals including reference uncertainty.}
 The dashed upper bound \(\cosh(4/3)/\sqrt{n_{\rm samp}}\) scales as \(n_{\rm samp}^{-1/2}\).}
 \label{fig:isingaccuracyplan}
\end{figure}

\subsection{\texorpdfstring{ {Target precision and sampling convergence}}{Target precision and sampling convergence}}
For the dynamical tests, we choose the initial state $\lvert0\rangle^{\otimes8}$ and the observable $\mathcal Q=\frac18\sum_{i=1}^{8}Z_i$, with $\norm{\mathcal Q}=1$.
We evaluate the normalized bias against the exact time-evolution result.
We simulate each sampled circuit classically and compute the observable expectation directly from its state vector. Therefore, measurement-shot noise is excluded. 

Figure~\ref{fig:isingaccuracyplan} tests {the following four aspects of the method. These are} bias convergence with circuit depth in panel (a), the depth cost of  {tighter target precisions} in panel (b),  {maintaining a fixed target precision} as evolution time increases in panel (c), and statistical convergence with the number of sampled circuits in panel (d).

Figure~\ref{fig:isingaccuracyplan}(a) tests the fixed  \(\mathcal{O}(N^{-r})\) bias decay associated with the bound in Eq.~\eqref{eq:shiftedbias}, examining whether increasing the matching order accelerates convergence with circuit depth. We vary \(N\) at fixed orders \(r=2,4,8\), for \(\tau=0.5\) and \(\tau=8.8\). At \(\tau=8.8\), the log--log slopes of the bias versus circuit depth in the large-\(N\) regime are \(-2.01\), \(-4.02\), and \(-7.99\) for \(r=2,4,8\), respectively, close to the corresponding values \(-r\) expected for \(N^{-r}\) decay. Thus, increasing the matching order produces a steeper decay of the bias with depth.

Figure~\ref{fig:isingaccuracyplan}(b) examines the  {polylogarithmic dependence on inverse target precision} of the sufficient depth bound in Eq.~\eqref{eq:quadraticresources}, testing how increasing the matching order allows  {tighter target precisions} to be met at fixed evolution time. We fix \(t=1\) and choose \(r=\max\{2,\lceil\ell_\varepsilon/\log2\rceil\}\)  {for each target precision} \(\varepsilon\), following Corollary~\ref{cor:quadratic}. The \(13\) markers correspond to  {target precisions} \(\varepsilon_j=10^{-j/2}\), \(j=0,\ldots,12\), with each marker showing the validated circuit depth at \(t=1\). Direct ensemble calculations confirm that all \(13\) tested targets are met at \(N=9(r-1)^3\), the threshold for the uniform overhead bound. {The lower-right inset plots the bias upper limit divided by $\varepsilon$ versus $1/\varepsilon$, with all points below the target line at unity.} The steps in the depth curve reflect changes in the integer order. Since \(r\) grows logarithmically with  {inverse target precision}, this depth choice grows as \(\mathcal O(\ell_\varepsilon^3)\).

Figure~\ref{fig:isingaccuracyplan}(c) 
{examines the time dependence of validated circuit depths at fixed $r=4$ and $\varepsilon=10^{-4}$. We search depths independently at each time, subject to the overhead threshold $N\ge9(r-1)^3=243$. The bias tests use Monte Carlo method with independent validation.}
The inset plots the Monte Carlo upper limit on the normalized bias defined in Eq.~\eqref{eq:normalized-bias-definition}, divided by the target  {$\varepsilon=10^{-4}$}, against evolution time \(t\), with both axes on logarithmic scales. Values at or below unity indicate that the bias upper limit meets the target.  { Our numerics confirm that 26 tested times meet the target precision. At shorter times, $13$ points remain at the minimum depth $N=243$ imposed by the overhead condition. For the remaining $13$ points above this threshold, the fitted depth scales as $N\propto t^{1.90}$ over $1.78\lesssim t\le10$, close to quadratic growth.}
 {Therefore, panels (b) and (c) show validated depth choices described by {Eq.~\eqref{eq:quadraticresources}} for this benchmark}. 

Figure~\ref{fig:isingaccuracyplan}(d) examines the statistical RMSE of the sampled estimator as a function of the number of circuits, comparing it with the bound implied by Eq.~\eqref{eq:componentsampling}. We use independent component samples with exact circuit expectations, fixing \(t=1\) and choosing \(r=2,4,8\) with \(N=9(r-1)^3\), respectively. For each setting, only \(n_{\rm samp}\) is varied. The statistical RMSE is evaluated relative to a separately  {computed, independent estimate of the} ensemble mean and is consistent with \(n_{\rm samp}^{-1/2}\). Averaging \(n_{\rm samp}\) independent samples divides the single-sample variance by \(n_{\rm samp}\). {Taking} the square root gives the common normalized RMSE upper bound \(\cosh(4/3)/\sqrt{n_{\rm samp}}\), shown by the dashed line. {We note that }hardware measurement-shot costs are not included in this exact-expectation convention.

\section{Discussion}\label{sec:discussion}
In this work, we introduced \qshiftplus{}, which uses auxiliary gate sampling to control the trade-off between sampling overhead and circuit depth in single-round qSHIFT~\cite{Lee2026}. For the single-round construction with \(N=r\), Eq.~\eqref{eq:fullmass} gives the exponentially growing upper bound \(Z^2=\mathcal{O}(16^r/r)\). Sampling \(N=r+a\) gates while matching {all Taylor-expansion coefficients} through \(\mathcal{O}(t^r)\) provides additional freedom to control the signed coefficients. With the nodes and weights of Eqs.~\eqref{eq:shiftednodes} and \eqref{eq:betaclosed}, the choice \(d=N/[9(r-1)^2]\) and \(N\ge9(r-1)^3\) guarantees \(Z^2\le S^2\le\cosh^2(4/3)\), where \(S=S_{r,N}(d)\). Thus, \(a=\Theta(r^3)\) is sufficient to bound the sampling overhead uniformly in \(r\) and \(L\). With exact circuit expectations, the { circuit sampling-variance bound in Eq.~\eqref{eq:componentsampling} gives the sufficient circuit sampling complexity \(n_{\rm samp}^{\mathrm{qSHIFT}^{+}}=\mathcal{O}(\max\{1,\varepsilon_{\rm stat}^{-2}\})\) (Eq.~\eqref{eq:auxcircuitsamplingcomplexity}) for statistical error \(\varepsilon_{\rm stat}\)}.

The same interpolation construction also controls the bias. Theorem~\ref{thm:shiftedbias} bounds the normalized bias at every nonnegative time, with time dependence \(\tau^{r+1}\) for \(0\le\tau\le1\) and \(\tau^{2r}\) for \(\tau\ge1\), where \(\tau=\lambda\Lambda t\). Writing \(\ell_\varepsilon=\log(e+\varepsilon^{-1})\), we choose \(r=\max\{2,\lceil\ell_\varepsilon/\log2\rceil\}=\Theta(\ell_\varepsilon)\) and increase \(N\) to {meet} both the bias and overhead conditions. Corollary~\ref{cor:quadratic} gives the sufficient number of elementary gates per sampled circuit for normalized bias at most \(\varepsilon\),
\begin{equation}
 N_{\mathrm{qSHIFT}^{+}}
 =\mathcal{O}\left(
 (\lambda\Lambda t)^2\ell_\varepsilon^2+\ell_\varepsilon^3\right).
\label{eq:qshiftplus-gate-scaling}
\end{equation}
This sufficient per-circuit  {gate complexity} bound is quadratic in time and polylogarithmic in  {inverse target precision}, with an additive time-independent contribution.

{ We compare gate complexity and circuit-sampling bounds of \qshiftplus{} with qDRIFT and Trotter--Suzuki formulas at the same target precision for the normalized bias \(\varepsilon\) and target statistical error \(\varepsilon_{\rm stat}\) assuming exact circuit expectations to exclude measurement-shot costs.}

\begin{table*}[t]
\centering
\small
\setlength{\tabcolsep}{7pt}
\setlength{\arrayrulewidth}{0.25pt}
\renewcommand{\arraystretch}{2.1}
\begin{tabular}{|c|c|c|}
\hline
\textbf{Method} & \makecell{\textbf{}\\\textbf{{Gate complexity}}} &
\textbf{{Circuit sampling complexity}}\\
\hline
\qshiftplus{} (This work)
& \(\displaystyle\mathcal{O}(\tau^2\ell_\varepsilon^2+\ell_\varepsilon^3)\)
& \(\displaystyle\mathcal{O}(\max\{1,\varepsilon_{\rm stat}^{-2}\})\)\\
\hline
qDRIFT~\cite{Campbell2019}
& \(\displaystyle\mathcal{O}(\max\{1,\tau^2\varepsilon^{-1}\})\)
& \(\displaystyle\mathcal{O}\left(\max\left\{1,
\frac{\min\{1,\tau^2/N_{\mathrm{qDRIFT}}\}}
{\varepsilon_{\rm stat}^2}\right\}\right)\)\\
\hline
Trotter--Suzuki~\cite{Suzuki1991,Childs2021}
& \(\displaystyle\mathcal{O}_p\left(
L^{2+1/p}(h_{\max}\Lambda t)^{1+1/p}
\varepsilon^{-1/p}\right)\)
& \(1\)\\
\hline
\end{tabular}
\caption{Sufficient upper bounds on  {gate complexity} per circuit and circuit sample counts for the same  {target precision for the normalized bias} \(\varepsilon\) and  {target precision for the normalized statistical RMSE} \(\varepsilon_{\rm stat}\), assuming exact circuit expectations. Here, \(\tau=\lambda\Lambda t\), \(\ell_\varepsilon=\log(e+\varepsilon^{-1})\), \(p=1\) or even, and \(h_{\max}=\max_i h_i\). The \qshiftplus{} matching order \(r=\Theta(\ell_\varepsilon)\) increases with target precision, while the Trotter--Suzuki order \(p\) is held fixed.  The qDRIFT sampling entry follows from the fixed-input moment bound of Ref.~\cite{Chen2021}, Lemma~3.7. {Circuit sampling complexity} includes circuit-selection randomness but {excludes} measurement noise. We note that the table does not compare all methods with  {order optimization based on target precision}.}
\label{tab:resources}
\end{table*}

\subsection{Comparison with qDRIFT}
For gate complexity, qDRIFT has the sufficient per-circuit bound \(N_{\mathrm{qDRIFT}}=\mathcal{O}(\max\{1,\tau^2/\varepsilon\})\)~\cite{Campbell2019}, whereas Eq.~\eqref{eq:qshiftplus-gate-scaling} gives polylogarithmic dependence on  {inverse target precision} for \qshiftplus{}. The latter bound also includes  {a contribution that depends on target precision but not on time}. At finite evolution time and target precision, the comparison depends on both parameters and on the prefactors in the bounds. {The} quoted scalings alone do not establish a uniform  {gate complexity} advantage.

For circuit sampling, qDRIFT has positive sampling weights but still fluctuates because its gate labels are random. For a fixed {initial} state and observable, the second-moment estimate of Chen et al.~\cite{Chen2021}, Lemma~3.7, implies \(\Var(X_{\mathrm{qDRIFT}})=\mathcal{O}(\tau^2/N_{\mathrm{qDRIFT}})\), where \(X_{\mathrm{qDRIFT}}\) is the circuit expectation normalized by \(\norm{\mathcal Q}\). Here, the moment estimate applies with the single-gate bound \(\norm{V_i-I}\le\tau/N_{\mathrm{qDRIFT}}\). Combining this estimate with \(|X_{\mathrm{qDRIFT}}|\le1\) and averaging independent circuits gives the sufficient sampling bound
\begin{equation*}
 n_{\rm samp}^{\mathrm{qDRIFT}}
 =\mathcal{O}\left(\max\left\{1,
 \frac{\min\{1,\tau^2/N_{\mathrm{qDRIFT}}\}}
 {\varepsilon_{\rm stat}^2}\right\}\right).
\end{equation*}
The qDRIFT sampling bound has no worse parameter dependence than the uniform \qshiftplus{} bound in Eq.~\eqref{eq:auxcircuitsamplingcomplexity}. For \(N_{\mathrm{qDRIFT}}\gg\tau^2\), it gains the small factor \(\tau^2/N_{\mathrm{qDRIFT}}\), until the sample count reaches the minimum of one. For shallower circuits, both estimates scale as \(\mathcal{O}(\max\{1,\varepsilon_{\rm stat}^{-2}\})\). Thus, the available sampling bounds favor qDRIFT in the deep-circuit regime and establish no regime of sampling advantage for \qshiftplus{} .

{ We want to remark that proven sufficient bounds do not exclude a sampling advantage for \qshiftplus{} in practice, since cancellations between components can reduce
the coefficient norm \(Z\) below the component bound \(S\).
A sharper analysis of the circuit sampling-variance may therefore improve this comparison.}

\subsection{Comparison with Trotter--Suzuki formulas}
For gate complexity, a Trotter--Suzuki formula of fixed order \(p\) has the standard norm-based sufficient bound~\cite{Campbell2019,Suzuki1991,Childs2021}
\begin{equation*}
 N_{\mathrm{Trotter}}=\mathcal{O}_p\left(
 \frac{L^{2+1/p}(h_{\max}\Lambda t)^{1+1/p}}
 {\varepsilon^{1/p}}\right).
\end{equation*}
Here, \(p\) is the approximation order of the product formula. We write \(h_{\max}=\max_i h_i\), and \(\mathcal{O}_p\) includes the order-dependent number of exponentials per step. The quoted bound contains an explicit factor \(L^{2+1/p}\), arising from applying all \(L\) Hamiltonian terms in each product-formula step together with the norm-based error estimate. In contrast, \qshiftplus{} samples Hamiltonian terms, and its gate bound in Eq.~\eqref{eq:qshiftplus-gate-scaling} has no explicit dependence on \(L\). Its dependence on the Hamiltonian still enters through \(\lambda=\sum_i h_i\) and \(\Lambda\), which need not remain fixed as \(L\) increases. At fixed Hamiltonian and nonzero time, this bound has algebraic dependence on  {inverse target precision}, whereas Eq.~\eqref{eq:qshiftplus-gate-scaling} gives polylogarithmic dependence for \qshiftplus{}.  {At fixed target precision}, however, the Trotter bound grows as \(t^{1+1/p}\), more slowly than the quadratic contribution for \qshiftplus{} when \(p>1\). {For} \(p=1\), both are quadratic. The quoted scalings therefore do not establish a uniform  {gate complexity} advantage. A comparison with  {\(p\) chosen as a function of target precision} must also retain its order-dependent cost.

For circuit sampling, a deterministic Trotter--Suzuki formula requires only one exact circuit expectation, giving \(n_{\rm samp}^{\mathrm{Trotter}}=1\). Thus, \qshiftplus{} offers no circuit-sampling advantage under this convention. 

Table~\ref{tab:resources} summarizes the resource bounds discussed above.

\subsection{Implementation}
 In implementation, \qshiftplus{} retains the elementary gates of qDRIFT~\cite{Campbell2019} {and uses} classical sampling probabilities and signed weights, requiring neither ancillary qubits nor the controlled operations
used in qSWIFT~\cite{Nakaji2024}.

Trotter--Suzuki formulas and qDRIFT can prepare an approximation to the time-evolved quantum state, which can then be measured or used in subsequent quantum operations. For qDRIFT, this guarantee applies to the output state averaged over random circuit choices~\cite{Campbell2019}.  {In contrast, \qshiftplus{} approximates the ideal density-matrix dynamics by a signed ensemble of circuit output states to achieve higher-order precision and expectation values of arbitrary observables are obtained from this common ensemble by classical reweighting.}

{ Rather than determining the \(L^N\) gate-sequence coefficients
individually in the original qSHIFT formulation~\cite{Lee2026},} the classical construction of \qshiftplus{} avoids determining all \(L^N\) gate-sequence coefficients. Matching reduces to the \(r\)-dimensional space \(\R_r\), and the constructive sampler uses only \(r\) interpolation weights. It samples a positive component followed by a gate sequence. Eq.~\eqref{eq:componentsampling} guarantees bounded variance for this sampler.

More broadly, strategies for reducing sampling overhead include optimizing quasiprobability decompositions, importance sampling, stratification, and control variates~\cite{Piveteau2022,importancesampling,Dai2026,Shyamsundar2025}. Exploring how these techniques can be combined with the auxiliary-gate construction of \qshiftplus{} is a direction for future work.

\section{Conclusion}
\label{sec:conclusion}
We have introduced \qshiftplus{}, which {describes density-matrix dynamics through signed ensembles and} uses auxiliary gate sampling to control the signed sampling overhead of single-round higher-order matching. {Sampling additional \(\Theta(r^3)\) auxiliary gates }suffices to keep this overhead bounded independently of the matching order \(r\) and the number of Hamiltonian terms. Choosing the matching order as a function of target precision then yields a sufficient { gate complexity bound }with polylogarithmic dependence on  {inverse target precision}. The construction combines  {higher-order matching }with  the elementary gate set of qDRIFT, without ancillary qubits or controlled operations.

These features make \qshiftplus{} a candidate building block for early fault-tolerant algorithms that  {extract observable expectations from dynamics of density-matrix ensemble}.

\section{Acknowledgment}
The authors thank Soonwon Choi for helpful comments. SC was supported by a KIAS Individual Grant (CG090601) at the Korea
Institute for Advanced Study and by the Quantum Simulator Development
Project for Materials Innovation through the National Research
Foundation of Korea (NRF) funded by the Korean government (Ministry
of Science and ICT (MSIT)) (No. NRF- 2023M3K5A1094813).
SL is supported by a KIAS Individual Grant via the Quantum Universe
Center (QP104301-6P104301) at the Korea Institute for Advanced Study and
by an Institute of Information \& Communications Technology Planning
\& Evaluation (IITP) grant funded by the Korean government (MSIT)
(No. 2022-0-01026). We used resources of the Center for Advanced Computation at Korea
Institute for Advanced Study and the National Energy Research Scientific Computing Center
(NERSC), a U.S. Department of Energy Office of Science User Facility operated under Contract
No. DE-AC02-05CH11231. 

\bibliography{qSHIFT_aux}

\onecolumngrid
\clearpage
\appendix

{\section{Construction and analysis of single-round qSHIFT}
\label{solution}}
{In this appendix, we construct the coefficients} \(c_{\svec}\) for single-round qSHIFT using \(N\) gates. Lemma~\ref{lem:fixed-depth-block-sums} establishes the finite block-sum identities used in the subsequent proofs. Lemma~\ref{lem:full} then verifies matching through order \(N\), and Corollary~\ref{cor:single-round-coefficient-norm} gives the quasiprobability \(\ell_1\)-norm bound stated in Eq.~\eqref{eq:fullmass}.

\subsection{Construction of the sequence coefficients}
\label{app:single-round-construction}

We divide a length-\(N\) gate sequence into \(|\vec n|\) consecutive blocks, with a constant label within each block. Their lengths are recorded in \(\vec n=(n_1,\ldots,n_{|\vec n|})\), where \(n_j\ge1\) and \(\sum_{j=1}^{|\vec n|}n_j=N\). We denote the set of all such vectors by \(\mathcal N_N\) and define
\begin{align}
 \omega_N(\vec{n})&=
 (-1)^N\frac{(-N)^{|\vec n|}}{\Gamma(|\vec n|+1)\prod_{j=1}^{|\vec n|}n_j},\label{eq:omega}\\
 c_{\svec}&=
 \sum_{\vec n\in\mathcal N_N}
 \omega_N(\vec{n})\sum_{\vec\ell\in\{1,\ldots,L\}^{|\vec n|}}
 p_{\vec\ell}\,\delta[\svec=\sigma(\vec\ell,\vec n)].
 \label{eq:full}
\end{align}
Here, \(\vec\ell\in\{1,\ldots,L\}^{|\vec n|}\) lists the independently  {sampled} block labels, \(p_{\vec\ell}=\prod_{j=1}^{|\vec n|}p_{\ell_j}\) is their joint probability, and \(\sigma(\vec\ell,\vec n)\) is the resulting gate sequence. Each label is  {sampled} once and then repeated throughout its block. Adjacent blocks may carry the same label, so a gate sequence can admit several block decompositions. Equation~\eqref{eq:full} sums the contributions from all such decompositions to obtain its coefficient \(c_{\svec}\).

We verify below that these coefficients reproduce the ideal Taylor expansion through order \(N\) and derive an upper bound on their \(\ell_1\)-norm, which controls the sampling overhead. We first establish the finite block-sum identities needed for both results.

\subsection{Finite identities for the block sums}
\label{app:composition-identities}
The matching proof and norm bound use signed and unsigned block sums at the fixed circuit depth \(N\). We denote these sums by \(A_\ell(-N)\) and \(A_\ell(N)\) respectively. Although the full circuit contains \(N\) gates, the matching proof also requires sums over blocks occupying only part of the circuit. We therefore define the block sums for \(0\le\ell\le N\) keeping \(N\) fixed.

\begin{lemma}[Block sums at fixed depth]\label{lem:fixed-depth-block-sums}
Let \(N\ge1\) be an integer. For each positive integer \(\ell\), let \(\mathcal N_\ell\) denote the set of ordered vectors of positive integers whose entries sum to \(\ell\). Define \(A_0(\pm N)=1\) and, for \(1\le\ell\le N\),
\begin{equation}
 A_\ell(\pm N)
 =\sum_{\vec n\in\mathcal N_\ell}
 \frac{(\pm N)^{|\vec n|}}{\Gamma(|\vec n|+1)\prod_{j=1}^{|\vec n|}n_j}.
 \label{eq:fixed-depth-block-sums}
\end{equation}
For \(0\le\ell\le N\), these sums satisfy
\begin{equation}
 A_\ell(-N)=(-1)^\ell{\frac{\Gamma(N+1)}{\Gamma(\ell+1)\Gamma(N-\ell+1)}},
 \qquad A_\ell(N)={\frac{\Gamma(N+\ell)}{\Gamma(\ell+1)\Gamma(N)}}.
 \label{eq:fixed-depth-block-sum-values}
\end{equation}
For an integer \(b\ge1\) and positive integers \(d_1,\ldots,d_b\) with \(d_{\mathrm{tot}}=\sum_{j=1}^{b} d_j\le N\), the signed sum obeys
\begin{equation}
 \sum_{\substack{n_1,\ldots,n_b\ge1\\\nu=\sum_{j=1}^{b} n_j\le N}}
 A_{N-\nu}(-N)\prod_{j=1}^b{\frac{\Gamma(n_j)}{\Gamma(d_j)\Gamma(n_j-d_j+1)}}
 =(-1)^{N-d_{\mathrm{tot}}}.
 \label{eq:fixed-depth-signed-convolution}
\end{equation}
{It} vanishes at integers \(1\le n<d\), and equals one when \(d=1\).
\end{lemma}
\begin{proof}
We first evaluate the block sums to prove Eq.~\eqref{eq:fixed-depth-block-sum-values}, and then use the signed result to establish the convolution identity in Eq.~\eqref{eq:fixed-depth-signed-convolution}.

{\textbf{Step 1. Evaluation of the block sums.}} 
We first rewrite Eq.~\eqref{eq:fixed-depth-block-sums} by grouping the length vectors according to their number \(b=|\vec n|\) of blocks. 
\begin{equation}
\begin{aligned}
& A_\ell(\pm N)\\
 =&\sum_{\vec n\in\mathcal N_\ell}
 \frac{(\pm N)^{|\vec n|}}{\Gamma(|\vec n|+1)\prod_{j=1}^{|\vec n|}n_j}{,}\\
 =&\sum_{b=1}^{\ell}
 \sum_{\substack{\vec n\in\mathcal N_\ell\\|\vec n|=b}}
 \frac{(\pm N)^b}{b!\prod_{j=1}^{b}n_j}{,}\\
 =&\sum_{b=1}^{\ell}\frac{(\pm N)^b}{b!}
 \sum_{\substack{n_1,\ldots,n_b\ge1\\n_1+\cdots+n_b=\ell}}
 \frac{1}{\prod_{j=1}^{b}n_j}.
\end{aligned}
 \label{eq:fixed-depth-block-count-decomposition}
\end{equation}
The final inner sum runs over the ordered positive block lengths with total length \(\ell\), while \(N\) remains fixed. Multiplying this expression by \(\ell\) and using \(\ell=n_1+\cdots+n_b\), we first sum over the numerator index \(j\), then use symmetry and cancel \(n_1\) { to obtain}
\begin{equation}
\begin{aligned}
& \ell A_\ell(\pm N)\\
 =&\sum_{b=1}^{\ell}\frac{(\pm N)^b}{b!}
 \sum_{\substack{n_1,\ldots,n_b\ge1\\n_1+\cdots+n_b=\ell}}
 \frac{n_1+\cdots+n_b}{\prod_{j=1}^{b}n_j}{,}\\
 =&\sum_{b=1}^{\ell}\frac{(\pm N)^b}{b!}\sum_{j=1}^{b}
 \sum_{\substack{n_1,\ldots,n_b\ge1\\n_1+\cdots+n_b=\ell}}
 \frac{n_j}{\prod_{k=1}^{b}n_k}{,}\\
 =&\sum_{b=1}^{\ell}\frac{b(\pm N)^b}{b!}
 \sum_{\substack{n_1,\ldots,n_b\ge1\\n_1+\cdots+n_b=\ell}}
 \frac{n_1}{\prod_{k=1}^{b}n_k}{,}\\
 =&\sum_{b=1}^{\ell}\frac{b(\pm N)^b}{b!}
 \sum_{\substack{n_1,\ldots,n_b\ge1\\n_1+\cdots+n_b=\ell}}
 \frac{1}{\prod_{j=2}^{b}n_j}{,}\\
 =&(\pm N)\sum_{v=0}^{\ell-1}\sum_{h=0}^{v}\frac{(\pm N)^h}{h!}
 \sum_{\substack{n_1,\ldots,n_h\ge1\\n_1+\cdots+n_h=v}}
 \frac{1}{\prod_{j=1}^{h}n_j}{,}\\
 =&(\pm N)\sum_{v=0}^{\ell-1}A_v(\pm N).
\end{aligned}
 \label{eq:fixed-depth-cumulative-recurrence}
\end{equation}
Subtracting the cumulative sums in Eq.~\eqref{eq:fixed-depth-cumulative-recurrence} at consecutive lengths gives, for \(2\le\ell\le N\),
\begin{equation}
\begin{aligned}
& \ell A_\ell(\pm N)-(\ell-1)A_{\ell-1}(\pm N)\\
 =&(\pm N)\left(\sum_{v=0}^{\ell-1}A_v(\pm N)-\sum_{v=0}^{\ell-2}A_v(\pm N)\right){,}\\
 =&(\pm N)A_{\ell-1}(\pm N).
\end{aligned}
 \label{eq:fixed-depth-consecutive-sum-difference}
\end{equation}
Rearranging yields the one-step recurrence below. It also holds at \(\ell=1\), since Eq.~\eqref{eq:fixed-depth-cumulative-recurrence} gives \(A_1(\pm N)=(\pm N)A_0(\pm N)\). Iterating from \(A_0(\pm N)=1\), we obtain
\begin{equation}
\begin{aligned}
 &A_\ell(\pm N)\\
 =&\frac{\pm N+\ell-1}{\ell}A_{\ell-1}(\pm N){,}\\
 =&\left(\prod_{r=1}^{\ell}\frac{\pm N+r-1}{r}\right)A_0(\pm N){,}\\
 =&\frac{1}{\ell!}\prod_{r=1}^{\ell}(\pm N+r-1).
\end{aligned}
 \label{eq:fixed-depth-iterated-product}
\end{equation}
For the negative sign, each numerator factor is \(-(N-r+1)\), {and for} the positive sign, the factors run from \(N\) to \(N+\ell-1\). Consequently,
\begin{equation}
\begin{aligned}
 &A_\ell(-N),\\
 =&\frac{(-1)^\ell}{\ell!}\prod_{r=1}^{\ell}(N-r+1),\\
 =&(-1)^\ell{\frac{\Gamma(N+1)}{\Gamma(\ell+1)\Gamma(N-\ell+1)}},\\
 \end{aligned}
 \label{eq:fixed-depth-product-binomial-evaluation}
\end{equation}
and
\begin{equation}
\begin{aligned}
 &A_\ell(N),\\
 =&\frac{1}{\ell!}\prod_{r=1}^{\ell}(N+r-1),\\
 =&{\frac{\Gamma(N+\ell)}{\Gamma(\ell+1)\Gamma(N)}}.
\end{aligned}
 \label{eq:fixed-depth-product-binomial-evaluation}
\end{equation}
At \(\ell=0\), both expressions equal \(A_0(\pm N)=1\), completing the proof of Eq.~\eqref{eq:fixed-depth-block-sum-values}.

{\textbf{Step 2. Signed convolution identity.}} We work with formal power series. Equation~\eqref{eq:fixed-depth-block-sum-values} and the binomial theorem give \(\sum_{\ell=0}^{N}A_\ell(-N)z^\ell=(1-z)^N\). Also, \({\frac{\Gamma(n)}{\Gamma(d)\Gamma(n-d+1)}}\) counts compositions of \(n\) into \(d\) positive parts, so \(\sum_{n=1}^{\infty}{\frac{\Gamma(n)}{\Gamma(d)\Gamma(n-d+1)}}z^n=(z+z^2+\cdots)^d=z^d/(1-z)^d\) {and terms} with \(n<d\) vanish. Multiplying these generating functions and using \(d_{\mathrm{tot}}=\sum_{j=1}^{b} d_j\), we obtain
\begin{equation}
\begin{aligned}
 &\left(\sum_{\ell=0}^{N}A_\ell(-N)z^\ell\right)
 \prod_{j=1}^{b}\left(\sum_{n_j=1}^{\infty}{\frac{\Gamma(n_j)}{\Gamma(d_j)\Gamma(n_j-d_j+1)}}z^{n_j}\right){,}\\
 =&(1-z)^N\prod_{j=1}^{b}\frac{z^{d_j}}{(1-z)^{d_j}}\\
 =&z^{d_{\mathrm{tot}}}(1-z)^{N-d_{\mathrm{tot}}}{,}\\
 =&\sum_{r=0}^{N-d_{\mathrm{tot}}}(-1)^r
 {\frac{\Gamma(N-d_{\mathrm{tot}}+1)}{\Gamma(r+1)\Gamma(N-d_{\mathrm{tot}}-r+1)}}z^{d_{\mathrm{tot}}+r}.
\end{aligned}
 \label{eq:fixed-depth-convolution-series-product}
\end{equation}
On the left{-hand side}, choosing terms with indices \(\ell,n_1,\ldots,n_b\) gives a power \(z^{\ell+\nu}\), where \(\nu=\sum_{j=1}^{b} n_j\). It contributes to the coefficient of \(z^N\) precisely when \(\ell=N-\nu\), which requires \(\nu\le N\). On the right{-hand side}, the power \(z^N\) occurs at \(r=N-d_{\mathrm{tot}}\), with coefficient \((-1)^{N-d_{\mathrm{tot}}}\). Comparing the coefficients of \(z^N\) on both sides therefore gives
\begin{equation}
 \sum_{\substack{n_1,\ldots,n_b\ge1\\\nu=\sum_{j=1}^{b} n_j\le N}}
 A_{N-\nu}(-N)\prod_{j=1}^{b}{\frac{\Gamma(n_j)}{\Gamma(d_j)\Gamma(n_j-d_j+1)}}
 =(-1)^{N-d_{\mathrm{tot}}},
 \label{eq:fixed-depth-convolution-coefficient}
\end{equation}
which proves Eq.~\eqref{eq:fixed-depth-signed-convolution}.
\end{proof}

\subsection{Verification of the matching conditions}
\label{app:single-round-matching}

\begin{lemma}[Order-\(N\) single-round qSHIFT solution]\label{lem:full}
The coefficients \(c_{\svec}\) defined in Eq.~\eqref{eq:full} satisfy the matching conditions in Eq.~\eqref{eq:matching} through order \(N\) using \(N\) gates, including the normalization \(\sum_{\svec\in\mathcal S_N}c_{\svec}=1\).
\end{lemma}
\begin{proof}
{\textbf{Step 1. Taylor expansion by blocks.}} Fix a word \(\omegavec\) with \(1\le |\omegavec|\le N\). To compute the coefficient of \(t^{|\omegavec|}\), expand each block evolution in powers of \(t\). Each contribution to this coefficient is specified by nonnegative integers \(q_j\), where block \(j\) contributes its term of order \(t^{q_j}\) and \(\sum_{j=1}^{|\vec n|} q_j=|\omegavec|\). A block with \(q_j=0\) contributes the identity and is called inactive. We call the blocks with \(q_j>0\) active and denote their  {positive expansion orders}, in sequence, by \(k_1,\ldots,k_b\). Thus{,} \(k_1+\cdots+k_b=|\omegavec|\) and \(b\le |\omegavec|\). Here{,} \(k_j\) is  {the exponent of $t$ contributed by} the \(j\)th active block, whereas \(n_j\) below is the number of gates in that block. 

We define
\begin{equation}
 \rho_{\omegavec}(\vec{k})=
 \sum_{\vec\ell\in\{1,\ldots,L\}^{|\vec k|}}
 p_{\vec\ell}\,\delta[\omegavec=\sigma(\vec\ell,\vec k)].
 \label{eq:rho}
\end{equation}
and we order these blocks according to the nested commutators. Reversing their order does not change the scalar weights. After the common factor \((i\lambda t/N)^{|\omegavec|}\) is removed, an active block of \(n_j\) gates contributes \(n_j^{k_j}/\Gamma(k_j+1)\). Multiplying this by the length factor \(1/n_j\) in Eq.~\eqref{eq:omega} gives \(n_j^{k_j-1}/\Gamma(k_j+1)\).

{\textbf{Step 2. Summation over inactive blocks.}} Fix the active lengths \(n_1,\ldots,n_b\) and write \(\nu=\sum_{j=1}^{b} n_j\). If there are \(h\) inactive blocks with lengths \(m_1,\ldots,m_h\), then \(\sum_{a=1}^{h} m_a=N-\nu\). Their labels sum out with weight one because each label is sampled from a normalized distribution. Preserving the order within the active and inactive lists, there are \({\frac{\Gamma(b+h+1)}{\Gamma(h+1)\Gamma(b+1)}}\) ways to interleave them. The placement factor combines with the common block-count weight as
\begin{equation}
 {\frac{\Gamma(b+h+1)}{\Gamma(h+1)\Gamma(b+1)}}\frac{(-N)^{b+h}}{\Gamma(b+h+1)}
 =\frac{(-N)^b}{\Gamma(b+1)}
  \frac{(-N)^h}{\Gamma(h+1)}.
 \label{eq:matching-inactive-placement-factor}
\end{equation}
After the active-block factors are separated, summing the remaining weights over all inactive lengths and counts gives
\begin{equation}
\begin{aligned}
 &(-1)^N\sum_{h=0}^{N-\nu}\frac{(-N)^h}{\Gamma(h+1)}
 \sum_{\substack{m_1,\ldots,m_h\ge1\\m_1+\cdots+m_h=N-\nu}}
 \frac{1}{\prod_{a=1}^{h}m_a}{,}\\
 =&(-1)^N A_{N-\nu}(-N),\\
 =&(-1)^N(-1)^{N-\nu}{\frac{\Gamma(N+1)}{\Gamma(N-\nu+1)\Gamma(\nu+1)}},\\
 =&(-1)^\nu{\frac{\Gamma(N+1)}{\Gamma(\nu+1)\Gamma(N-\nu+1)}}.
\end{aligned}
 \label{eq:matching-inactive-length-sum}
\end{equation}
The empty tuple at \(h=0\) contributes one when \(N-\nu=0\) and zero otherwise. The second equality uses Eq.~\eqref{eq:fixed-depth-block-sum-values}. Combining the active Taylor factors, the label probabilities, and Eq.~\eqref{eq:matching-inactive-length-sum}, we obtain
\begin{align}
 \sum_{\svec\in\mathcal S_N}c_{\svec}B_{\omegavec,\svec}
 &=\sum_{b=1}^{|\omegavec|}\frac{(-N)^b}{\Gamma(b+1)}
 \sum_{\substack{k_1+\cdots+k_b=|\omegavec|\\k_j\ge1}}
 \rho_{\omegavec}(\vec{k})\,\mathcal C_N(\vec{k}),\label{eq:fullverify}\\
 \mathcal C_N(\vec{k})&=
 \sum_{\substack{n_1,\ldots,n_b\ge1\\\nu=\sum_{j=1}^{b}n_j\le N}}
 \frac{(-1)^\nu\Gamma(N+1)}{\Gamma(\nu+1)\Gamma(N-\nu+1)}
 \prod_{j=1}^{b}\frac{n_j^{k_j-1}}{\Gamma(k_j+1)}.
 \label{eq:canceldef}
\end{align}

{\textbf{Step 3. Cancellation and matching.}} We first evaluate the signed length sum on a polynomial basis. For an integer \(d\ge1\), define
\begin{equation}
 b_d(n)=\frac{1}{\Gamma(d)}\prod_{v=1}^{d-1}(n-v),
 \qquad \deg b_d=d-1,
 \qquad b_d(0)=(-1)^{d-1}.
 \label{eq:matching-binomial-polynomial-basis}
\end{equation}
 Multiplying {the signed convolution identity in Eq.~\eqref{eq:fixed-depth-signed-convolution}} by \((-1)^N\) and using Eq.~\eqref{eq:matching-inactive-length-sum} gives, for \(d_{\mathrm{tot}}=\sum_{j=1}^{b}d_j\le N\),
\begin{equation}
\begin{aligned}
 &\sum_{\substack{n_1,\ldots,n_b\ge1\\\nu=\sum_{j=1}^{b}n_j\le N}}
 (-1)^\nu{\frac{\Gamma(N+1)}{\Gamma(\nu+1)\Gamma(N-\nu+1)}}\prod_{j=1}^{b}b_{d_j}(n_j) =(-1)^N(-1)^{N-d_{\mathrm{tot}}}
 =(-1)^{d_{\mathrm{tot}}}
 =(-1)^b\prod_{j=1}^{b}b_{d_j}(0).
\end{aligned}
 \label{eq:matching-basis-signed-evaluation}
\end{equation}
Because \(b_1,b_2,\ldots\) have consecutive degrees and nonzero leading coefficients, each polynomial \(f_j\) has an expansion \(f_j(n)=\sum_{d=1}^{\deg f_j+1}\alpha_{j,d}b_d(n)\). If \(\sum_{j=1}^{b}\deg f_j\le N-b\), every basis product in \(\prod_{j=1}^{b}f_j(n_j)\) satisfies \(\sum_{j=1}^{b}d_j\le\sum_{j=1}^{b}(\deg f_j+1)\le N\). Applying Eq.~\eqref{eq:matching-basis-signed-evaluation} term by term and recombining the expansions therefore yields
\begin{equation}
 \sum_{\substack{n_1,\ldots,n_b\ge1\\\nu=\sum_{j=1}^{b}n_j\le N}}
 (-1)^\nu{\frac{\Gamma(N+1)}{\Gamma(\nu+1)\Gamma(N-\nu+1)}}\prod_{j=1}^{b}f_j(n_j)
 =(-1)^b\prod_{j=1}^{b}f_j(0).
 \label{eq:matching-polynomial-signed-evaluation}
\end{equation}
In Eq.~\eqref{eq:canceldef}, the factors are \(f_j(n)=n^{k_j-1}/\Gamma(k_j+1)\), and their total degree is \(\sum_{j=1}^{b}(k_j-1)=|\omegavec|-b\le N-b\). A factor with \(k_j=1\) is the constant polynomial one, whereas a factor with \(k_j>1\) vanishes at zero. Thus{,} Eq.~\eqref{eq:matching-polynomial-signed-evaluation} gives
\begin{equation}
 \mathcal C_N(\vec k)=
 \begin{cases}
 (-1)^b,& k_1=\cdots=k_b=1,\\
 0,& \text{at least one }k_j>1.
 \end{cases}
 \label{eq:matching-active-order-cancellation}
\end{equation}
Since \(\sum_{j=1}^{b}k_j=|\omegavec|\), the surviving term has \(b=|\omegavec|\). Each active block then supplies one letter of the word, so \(\rho_{\omegavec}(1,\ldots,1)=p_{\omegavec}\). Substituting into Eq.~\eqref{eq:fullverify} gives
\begin{equation}
\begin{aligned}
& \sum_{\svec\in\mathcal S_N}c_{\svec}B_{\omegavec,\svec}=\frac{(-N)^{|\omegavec|}}{\Gamma(|\omegavec|+1)}
 p_{\omegavec}(-1)^{|\omegavec|}=\frac{N^{|\omegavec|}}{|\omegavec|!}p_{\omegavec}
 =T_{\omegavec},
\end{aligned}
 \label{eq:matching-surviving-word-coefficient}
\end{equation}
which establishes the matching conditions for \(1\le|\omegavec|\le N\). At order zero, all blocks are inactive. Summing the normalized label distributions in Eq.~\eqref{eq:full} gives
\begin{equation}
 \sum_{\svec\in\mathcal S_N}c_{\svec}
 =\sum_{\vec n\in\mathcal N_N}\omega_N(\vec n)
 =(-1)^N A_N(-N)
 =(-1)^N(-1)^N
 =1.
 \label{eq:matching-zero-order-normalization}
\end{equation}
This completes the matching through order \(N\) including normalization.
\end{proof}

\subsection{Bound on the quasiprobability norm}
\label{app:single-round-norm}

\begin{corollary}[Single-round quasiprobability norm]\label{cor:single-round-coefficient-norm}
For the coefficients in Eq.~\eqref{eq:full}, the normalization factor \(Z=\sum_{\svec\in\mathcal S_N}|c_{\svec}|\) satisfies
\begin{equation}
 \sum_{\svec\in\mathcal S_N}|c_{\svec}|
 \le\sum_{\vec n\in\mathcal N_N}|\omega_N(\vec n)|
 =A_N(N)=\frac{\Gamma(2N)}{\Gamma(N)\Gamma(N+1)}.
\label{eq:original-coefficient-norm-bound}
\end{equation}
\end{corollary}
\begin{proof}
For each fixed block-length vector \(\vec n\), independent sampling of the block labels gives a normalized distribution over gate sequences. Applying the triangle inequality to Eq.~\eqref{eq:full} therefore bounds \(Z\) by \(\sum_{\vec n\in\mathcal N_N}|\omega_N(\vec n)|\). By Eq.~\eqref{eq:omega}, this sum is \(A_N(N)\). Lemma~\ref{lem:fixed-depth-block-sums} evaluates it as the gamma-function ratio above. This proves Eq.~\eqref{eq:fullmass}.
\end{proof}

{\section{Auxiliary sampling and moment reduction for \qshiftplus{}}
\label{app:qshiftplus-sampling}}
{In this appendix, we establish the normalization of the positive sampling distributions and prove the moment-space reduction used to construct \qshiftplus{}.} We extend the fixed-depth block sums of Appendix~\ref{solution} to a variable parameter and use its order-\(N\) single-round solution as the reference for moment matching. Throughout, \(N=r+a\) with \(a\ge0\). {The} auxiliary construction requires matching only through order \(r\).

\subsection{Parameterized block sums}
\label{app:parameterized-composition-identities}
We extend the block sums from the fixed arguments \(\pm N\) in Appendix~\ref{solution} to a real parameter \(\theta\). The resulting polynomial family \(A_\ell(\theta)\) recovers those sums at \(\theta=\pm N\). Positive values of \(\theta\) define the sampling distributions, while the polynomial continuation to \(\theta=-N\) connects their moments to the single-round reference solution.

\begin{lemma}[Finite composition identities]\label{lem:finite}
Define \(A_0(\theta)=1\) and, for \(\ell\ge1\),
\begin{equation}
 A_\ell(\theta)=\sum_{\vec n\in\mathcal N_\ell}
 \frac{\theta^{|\vec n|}}{\Gamma(|\vec n|+1)\prod_{j=1}^{|\vec n|}n_j}.
 \label{eq:Adef}
\end{equation}
Then, for \(\theta>0\),
\begin{equation}
 A_\ell(\theta)=\frac{\Gamma(\theta+\ell)}
 {\Gamma(\theta)\Gamma(\ell+1)}.
 \label{eq:Anorm}
\end{equation}
For positive integers \(d_1,\ldots,d_b\) and \(d_{\mathrm{tot}}=\sum_{j=1}^{b}d_j\le N\),
\begin{align}
 &\sum_{\substack{n_1,\ldots,n_b\ge1\\\nu=\sum_{j=1}^{b} n_j\le N}}
 A_{N-\nu}(\theta)
 \prod_{j=1}^b\frac{\Gamma(n_j)}{\Gamma(d_j)\Gamma(n_j-d_j+1)}
 =A_{N-d_{\mathrm{tot}}}(\theta+d_{\mathrm{tot}}).
 \label{eq:conv}
\end{align}
For integer \(d_j\ge1\), the quotient involving \(n_j\) means the polynomial \(\prod_{v=1}^{d_j-1}(n_j-v)/\Gamma(d_j)\). It is zero at integers \(1\le n_j<d_j\), and the empty product for \(d_j=1\) equals one. Likewise, \(A_\ell(\theta)\) is the polynomial defined by Eq.~\eqref{eq:Adef}, including at negative \(\theta\). We evaluate these continuations rather than individual divergent gamma factors.
\end{lemma}
\begin{proof}
{\textbf{Step 1. Recurrence and cumulative sum.}} The symmetry argument used in Appendix~\ref{solution} applies with the fixed argument replaced by \(\theta\). Multiplying each summand of Eq.~\eqref{eq:Adef} by \(\ell=\sum_{j=1}^{|\vec n|} n_j\) gives the first identity below. Subtracting its counterpart at \(\ell-1\) then gives the second { identity below.}
\begin{equation}
\begin{aligned}
 \ell A_\ell(\theta)&=\theta\sum_{v=0}^{\ell-1}A_v(\theta),\\
 \ell A_\ell(\theta)&=(\theta+\ell-1)A_{\ell-1}(\theta).
\end{aligned}
\label{eq:parameterized-block-recurrence}
\end{equation}
For \(\ell=1\), the second identity follows directly from \(A_0(\theta)=1\). Iterating it yields the polynomial \(A_\ell(\theta)=\prod_{v=0}^{\ell-1}(\theta+v)/\Gamma(\ell+1)\), which gives Eq.~\eqref{eq:Anorm} for \(\theta>0\). The first identity, evaluated at \(\ell=M+1\), consequently gives
\begin{equation}
 \sum_{v=0}^{M}A_v(\theta)
 =\frac{M+1}{\theta}A_{M+1}(\theta)
 =A_M(\theta+1),
 \qquad \theta>0.
\label{eq:parameterized-cumulative-sum}
\end{equation}
The equality between the finite sum and \(A_M(\theta+1)\) extends to every real \(\theta\), since both are polynomials.

{\textbf{Step 2. Convolution by repeated cumulative sums.}} For positive integer \(n_j\), the quotient in Eq.~\eqref{eq:conv} equals \({\frac{\Gamma(n_j)}{\Gamma(d_j)\Gamma(n_j-d_j+1)}}\), the number of ordered decompositions of \(n_j\) into \(d_j\) positive parts. Thus{,} summing over the active lengths and these decompositions is equivalent to summing over \(d_{\mathrm{tot}}\) positive lengths. Subtracting one from each of them gives nonnegative integers \(u_1,\ldots,u_{d_{\mathrm{tot}}}\), with total at most \(N-d_{\mathrm{tot}}\).

To evaluate the resulting sum, define \(S_0(M;\theta)=A_M(\theta)\) and, for \(q\ge1\),
\begin{equation}
\begin{aligned}
& S_q(M;\theta)\\
 =&\sum_{\substack{u_1,\ldots,u_q\ge0\\
                    u_1+\cdots+u_q\le M}}
 A_{M-u_1-\cdots-u_q}(\theta){,}\\
 =&\sum_{u=0}^{M}S_{q-1}(M-u;\theta).
\end{aligned}
\label{eq:parameterized-repeated-cumulative-sum}
\end{equation}
If \(S_{q-1}(M;\theta)=A_M(\theta+q-1)\), Eq.~\eqref{eq:parameterized-cumulative-sum} gives \(S_q(M;\theta)=A_M(\theta+q)\). Induction starting at \(q=0\) therefore evaluates the left side of Eq.~\eqref{eq:conv} as
\begin{equation}
 S_{d_{\mathrm{tot}}}(N-d_{\mathrm{tot}};\theta)
 =A_{N-d_{\mathrm{tot}}}(\theta+d_{\mathrm{tot}}).
\label{eq:parameterized-convolution-evaluation}
\end{equation}
\end{proof}

For \(\theta>0\), Eq.~\eqref{eq:Anorm} gives \(A_N(\theta)=\Gamma(\theta+N)/[\Gamma(\theta)\Gamma(N+1)]\). Thus{,} the block weights in Eq.~\eqref{eq:w} are the positive summands of Eq.~\eqref{eq:Adef} divided by their sum. They satisfy \(\sum_{\vec n\in\mathcal N_N}w_\theta(\vec n)=1\). The induced sequence distribution \(\pi_\theta\) is therefore also normalized.

\subsection{Proof of the moment-space reduction}
\label{app:moment-space-proof}
We prove Lemma~\ref{lem:moment} { by showing that} the moments through order \(r\) belong to \(\R_r\).

\begin{proof}
{\textbf{Step 1. Blockwise expansion.}} The empty-word moment is one by normalization. Fix a word \(\omegavec\) with \(1\le|\omegavec|\le r\). We reuse the blockwise expansion leading to Eqs.~\eqref{eq:fullverify} and \eqref{eq:canceldef}, with the signed block weights replaced by \(w_\theta\) for \(\theta>0\). The active-block factor \((-N)^b\) becomes \(\theta^b\). Writing \(\nu=\sum_{j=1}^{b} n_j\), the normalized inactive-block sum \((-1)^\nu{\frac{\Gamma(N+1)}{\Gamma(\nu+1)\Gamma(N-\nu+1)}}=A_{N-\nu}(-N)/A_N(-N)\) becomes \(A_{N-\nu}(\theta)/A_N(\theta)\). The Taylor factors and label weights \(\rho_{\omegavec}(\vec k)\) defined in Eq.~\eqref{eq:rho} are unchanged. Thus{,} the averaged coefficient \(f_{\omegavec}(\theta)=\sum_{\svec\in\mathcal S_N}\pi_\theta(\svec)B_{\omegavec,\svec}\) is
\begin{equation}
\begin{aligned}
 f_{\omegavec}(\theta)&=
 \frac1{A_N(\theta)}\sum_{b=1}^{|\omegavec|}\frac{\theta^b}{\Gamma(b+1)}
 \sum_{\substack{k_1+\cdots+k_b=|\omegavec|\\k_j\ge1}}
 \rho_{\omegavec}(\vec{k})\,L_{\vec{k}}(\theta),\\
 L_{\vec{k}}(\theta)&=
 \sum_{\substack{n_1,\ldots,n_b\ge1\\\nu=\sum_{j=1}^{b}n_j\le N}}
 A_{N-\nu}(\theta)\prod_{j=1}^{b}\frac{n_j^{k_j-1}}{\Gamma(k_j+1)}.
\end{aligned}
\label{eq:moment-block-expansion}
\end{equation}

{\textbf{Step 2. Polynomial basis and convolution.}} Use the polynomials \(b_d(n)\) defined in Eq.~\eqref{eq:matching-binomial-polynomial-basis}. Because their degrees are \(d-1\) with nonzero leading coefficients, each active-block factor has a unique expansion
\begin{equation}
 \frac{n^{k_j-1}}{\Gamma(k_j+1)}
 =\sum_{d=1}^{k_j}\alpha_{k_j,d}\,b_d(n),
\label{eq:moment-active-polynomial-expansion}
\end{equation}
where the coefficients \(\alpha_{k_j,d}\) are independent of \(\theta\). Substituting these expansions into \(L_{\vec k}\) and applying Eq.~\eqref{eq:conv} term by term gives
\begin{equation}
 L_{\vec k}(\theta)
 =\sum_{d_1=1}^{k_1}\cdots\sum_{d_b=1}^{k_b}
 \left(\prod_{j=1}^{b}\alpha_{k_j,d_j}\right)
 A_{N-d_{\mathrm{tot}}}(\theta+d_{\mathrm{tot}}),
\label{eq:moment-length-convolution-reduction}
\end{equation}
where \(d_{\mathrm{tot}}=\sum_{j=1}^{b} d_j\). The ranges of the basis indices imply \(b\le d_{\mathrm{tot}}\le|\omegavec|\le N\), so the convolution identity applies to every term.

{\textbf{Step 3. Normalization and rational-function structure.}} Each term in Eq.~\eqref{eq:moment-block-expansion} is now a \(\theta\)-independent constant times \(\theta^b A_{N-d_{\mathrm{tot}}}(\theta+d_{\mathrm{tot}})/A_N(\theta)\). For \(\theta>0\), Eq.~\eqref{eq:Anorm} gives
\begin{equation}
\begin{aligned}
 &\theta^b \frac{A_{N-d_{\mathrm{tot}}}(\theta+d_{\mathrm{tot}})}
 {A_N(\theta)}{,}\\
=&
 \frac{\theta^b\Gamma(\theta+N)}
 {\Gamma(\theta+d_{\mathrm{tot}})\Gamma(N-d_{\mathrm{tot}}+1)}
 \frac{\Gamma(\theta)\Gamma(N+1)}{\Gamma(\theta+N)}{,}\\
=&
 \frac{\Gamma(N+1)}{\Gamma(N-d_{\mathrm{tot}}+1)}
 \frac{\theta^b\Gamma(\theta)}{\Gamma(\theta+d_{\mathrm{tot}})}{,}\\
=&
 \frac{\Gamma(N+1)}{\Gamma(N-d_{\mathrm{tot}}+1)}
 \frac{\theta^{b-1}}{\prod_{j=1}^{d_{\mathrm{tot}}-1}(\theta+j)}.
\end{aligned}
\label{eq:moment-rational-factor}
\end{equation}
The last line defines the rational continuation without evaluating singular gamma factors. Its denominator has distinct roots among \(-1,\ldots,-(|\omegavec|-1)\). Also, \(b\le d_{\mathrm{tot}}\) ensures that its numerator degree does not exceed its denominator degree. Its partial-fraction expansion therefore contains only a constant and simple-pole terms. Finite linear combinations preserve this structure, giving
\begin{equation}
 f_{\omegavec}(\theta)
 =a_{\omegavec,0}
 +\sum_{j=1}^{|\omegavec|-1}\frac{a_{\omegavec,j}}{\theta+j}
 \in\R_r,
\label{eq:moment-partial-fraction-membership}
\end{equation}
with coefficients independent of \(\theta\). For \(|\omegavec|=1\), the sum is empty and the moment is constant. Together with the empty-word moment, this proves membership in \(\R_r\) for all required words.

\end{proof}

\subsection{Evaluation at the single-round reference solution}
\label{app:reference-moment-targets}
We verify the reference identity used in Eq.~\eqref{eq:auxiliary-reference-moment-matching}. Since \(|\omegavec|\le r\le N\), none of the possible poles is \(-N\). Moreover, the polynomial formula for \(A_N\) gives \(A_N(-N)=(-1)^N\). Thus{,} the normalized block weight has the well-defined continuation
\begin{equation}
 \left.w_\theta(\vec n)\right|_{\theta=-N}
 =\frac{(-N)^{|\vec n|}}
 {A_N(-N)\Gamma(|\vec n|+1)\prod_{j=1}^{|\vec n|} n_j}
 =\omega_N(\vec n).
\label{eq:moment-reference-block-continuation}
\end{equation}
The label-sampling rule is unchanged, so the continued sequence coefficients \(\pi_{-N}(\svec)\) are exactly the single-round coefficients in Eq.~\eqref{eq:full}. Lemma~\ref{lem:full} proves that these coefficients match through order \(N\). Consequently,
\begin{equation}
 f_{\omegavec}(-N)
 =\sum_{\svec\in\mathcal S_N}\pi_{-N}(\svec)B_{\omegavec,\svec}
 =T_{\omegavec},
 \qquad |\omegavec|\le r\le N.
\label{eq:moment-reference-target-evaluation}
\end{equation}
This establishes the target evaluation used in Section~{\ref{sec:auxiliary}}.

\section{Circuit sampling-variance expansion about zero time}
\label{app:perturbative}
{In this appendix, we identify the exact zero-time variance caused by signed reweighting and bound its change under time evolution.} This gives the expansion used in Sec.~\ref{sec:single}. Fix \(N\) and \(r\), together with real coefficients \(c_{\svec}\) satisfying \(\sum_{\svec\in\mathcal S_N}c_{\svec}=1\). The sampling law \(q_{\svec}=|c_{\svec}|/Z\) and the weights \(W_{\svec}=Z\sgn(c_{\svec})\) are held fixed as the time varies. Write
\begin{equation}
 f_{\svec}(t)=\langle\mathcal Q(t)\rangle_{\svec},
 \qquad f_0=\langle\mathcal Q(0)\rangle=\Tr(\rho\mathcal Q).
 \label{eq:variance-circuit-expectation-definition}
\end{equation}
At \(t=0\), every circuit is the identity, so \(f_{\svec}(0)=f_0\) for every sequence. The subscript zero denotes this common value. Normalization gives \(\E_q[W_{\svec}]=\sum_{\svec\in\mathcal S_N}c_{\svec}=1\), while \(W_{\svec}^2=Z^2\) on the sampling support. Hence
\begin{equation}
 \Var_q\left(W_{\svec}f_{\svec}(0)\right)
 =f_0^2\left(\E_q[W_{\svec}^2]-\E_q[W_{\svec}]^2\right)
 =(Z^2-1)f_0^2.
 \label{eq:variance-exact-zero-time}
\end{equation}
This identity requires no Taylor approximation or bias assumption. When \(Z>1\) and \(f_0\ne0\), the variance is positive despite identical circuit expectations { because it arises} entirely from the fluctuating signed weights. This is the zero-time manifestation of the sign problem for the chosen estimator.

We next evaluate how time evolution changes this variance. We apply the result at finite times satisfying \(\lambda\Lambda t/N<1\), retaining the remainder explicitly. Derivatives at zero determine the Taylor coefficients, while the remainder bounds are evaluated at the actual simulation time. Differentiating the circuit-evolved expectation value with respect to \(t\) gives
\begin{equation}
 f_{\svec}(t)=f_0+t f'_{\svec}(0)+\mathcal{O}_N\left(t^2\right),
 \qquad
 f'_{\svec}(0)=\frac{i\lambda}{N}\sum_{j=1}^N
 \Tr\left(\rho[H_{s_j},\mathcal Q]\right).
 \label{eq:variance-circuit-taylor-expansion}
\end{equation}
The first-order Taylor remainder has magnitude at most
$2(\lambda\Lambda t)^2\norm{\mathcal Q}$, since the product rule
and unitarity bound the second time derivative of the circuit-evolved observable by
$(2\lambda\Lambda)^2\norm{\mathcal Q}$.
This justifies the explicit remainder scale in
Eq.~\eqref{eq:circuitperturbative}.
Substituting this expansion into Eq.~\eqref{eq:circuitvariance}
and using $\sum_{\svec\in\mathcal S_N}q_{\svec}=\sum_{\svec\in\mathcal S_N}c_{\svec}=1$ gives
\begin{equation}
 \Var_q\left(W_{\svec}f_{\svec}(t)\right)
 =(Z^2-1)f_0^2
 +2t f_0\sum_{\svec\in\mathcal S_N}(Z^2q_{\svec}-c_{\svec})f'_{\svec}(0)
 +\mathcal{O}_{N,r}\left(t^2\right).
 \label{eq:variancefirstorder}
\end{equation}
The constant term is the exact zero-time variance in Eq.~\eqref{eq:variance-exact-zero-time}. {The} linear term describes its initial change under time evolution. The finite-time estimate below bounds the full difference from the zero-time value, including the linear term. For  {the estimator obtained by averaging} \(n_{\rm samp}\) independent samples, the entire variance is divided by \(n_{\rm samp}\). If \(Z=1\) or \(f_0=0\), both the constant and linear terms vanish, so the first possible contribution is of order \(t^2\).

The dependence of the remainder on $N$ can also be bounded directly.
Integrating the time derivative of each gate's Heisenberg evolution and summing the successive differences over the $N$ gates gives
\begin{equation}
 \max_{\svec}|f_{\svec}(t)-f_0|
 \le2\lambda\Lambda t\norm{\mathcal Q}.
 \label{eq:variance-circuit-change-bound}
\end{equation}
Since $|f_{\svec}(t)|,|f_0|\le\norm{\mathcal Q}$,
$|\sum_{\svec\in\mathcal S_N}c_{\svec}f_{\svec}(t)|\le Z\norm{\mathcal Q}$,
and $Z\ge1$, taking the difference of squares in
Eq.~\eqref{eq:circuitvariance} yields
\begin{align}
 \left|\Var_q\left(W_{\svec}f_{\svec}(t)\right)
 -(Z^2-1)f_0^2\right|
 &\le4Z^2\norm{\mathcal Q}
 \max_{\svec}|f_{\svec}(t)-f_0|\le8\lambda\Lambda tZ^2\norm{\mathcal Q}^2.
 \label{eq:varianceremainder}
\end{align}
Equation~\eqref{eq:varianceremainder} bounds the finite-time correction without assuming that it is small. Approximating the full variance by its zero-time value requires an additional condition. When \((Z^2-1)f_0^2>0\), a sufficient condition for small relative error is
\begin{equation}
 8\lambda\Lambda tZ^2\norm{\mathcal Q}^2
 \ll (Z^2-1)f_0^2.
 \label{eq:variance-zero-time-dominance}
\end{equation}
This ensures that the remainder is small compared with the retained
variance term. It is stronger than the per-gate condition
$\lambda\Lambda t/N<1$. Decreasing the gate duration $\lambda t/N$ solely by
increasing $N$ does not guarantee leading-order dominance at fixed $t$.
Moreover, order-$r$ matching cancels signed Taylor coefficients in
the mean, whereas the second moment contains absolute coefficients.
Consequently, a small bias does not itself control the variance
remainder.
The coefficient bound in Eq.~\eqref{eq:varbound} remains valid
independently of this approximation. The component sampler in
Eq.~\eqref{eq:componentsampling} and Proposition~\ref{prop:observable}
bound the full circuit sampling-variance without requiring
leading-order dominance.

\section{Exact evaluation of the quasiprobability norm}
\label{app:massmc}
{In this appendix, we describe the exact evaluation of the quasiprobability norm \(Z\) used in Fig.~\ref{fig:isingmass}.} We use the positive nodes and weights in Eqs.~\eqref{eq:shiftednodes} and \eqref{eq:betaclosed}, with \(d=N/[9(r-1)^2]\). We enumerate all binary gate sequences for \(r\le N\le16\). The label probabilities are \(p_1=10/11\) and \(p_2=1/11\).

Component probabilities can be evaluated from the maximal constant runs of a gate sequence. Let \(R(\svec)\) denote the number of these runs. If run \(b\) has length \(n_b\) and label \(i_b\), define positive coefficients by
\begin{equation}
 b_{0,0}=1,\qquad
 b_{n,k}=\frac{n-1}{n}b_{n-1,k}+\frac{k}{n}b_{n-1,k-1},
 \qquad b_{n,0}=0\quad(n\ge1),
 \label{eq:run-coefficient-recurrence}
\end{equation}
with out-of-range coefficients set to zero. They sum the inverse-length products over decompositions of one run into \(k\) blocks. Multiplication over runs gives the following polynomial and component probability for {\(0<\theta\)}. The variable \(z\) is an auxiliary scalar, and \(g_{\svec,j}\) denotes its degree-\(j\) coefficient.
\begin{align}
 G_{\svec}(z)&=\prod_{b=1}^{R(\svec)}\sum_{k=1}^{n_b}b_{n_b,k}p_{i_b}^kz^k
 =\sum_{j=1}^{N}g_{\svec,j}z^j,
 \label{eq:run-generating-polynomial}\\
 \pi_\theta(\svec)&=
 \frac{\Gamma(N+1)\Gamma(\theta)}{\Gamma(N+\theta)}
 \sum_{j=1}^{N}\frac{g_{\svec,j}\theta^j}{\Gamma(j+1)}.
 \label{eq:sequence-probability-generating-polynomial}
\end{align}
At infinity, \(\pi_\infty(\svec)=\prod_{j=1}^Np_{s_j}\), the endpoint is evaluated directly. At finite nodes, the sum is evaluated with logarithmic factors, using \(\Gamma(N+\theta)/\Gamma(\theta)=\prod_{j=0}^{N-1}(\theta+j)\) to avoid subtracting large log-gamma values.

Since the run polynomials multiply commutatively, sequences with the same run-length and label histogram have the same probability under every component. Let \(\mathcal H_N\) be the set of run-length and label histograms of the binary length-\(N\) sequences. We enumerate their multiplicities \(M_h\) and evaluate one representative \(\svec_h\) per histogram \(h\in\mathcal H_N\). The exact finite sum is
\begin{equation}
 Z=\sum_{h\in\mathcal H_N} M_h\left|\sum_{k=0}^{r-1}\beta_k\pi_{\theta_k}(\svec_h)\right|,
 \qquad \sum_{h\in\mathcal H_N}M_h=2^N.
 \label{eq:histogram-exact-quasiprobability-norm}
\end{equation}
We verify component normalization, \(\sum_{h\in\mathcal H_N}M_h\pi_{\theta_k}(\svec_h)=1\), signed normalization, and the interpolation constraints. The largest observed component-normalization error is below \(10^{-13}\). As an independent probability check, constant-label sequences satisfy
\begin{equation}
 \pi_\theta(i^N)=\prod_{j=0}^{N-1}\frac{\theta p_i+j}{\theta+j},
 \label{eq:constant-sequence-probability-check}
\end{equation}
for $\theta>0$. 
We also check \(1\le Z\le S_{r,N}(d)\) and agreement between the explicit sum of absolute interpolation weights and Eq.~\eqref{eq:mass}. For the wider depth range in Fig.~\ref{fig:isingmass}(b), we evaluate only the exact component bound from Eq.~\eqref{eq:mass}.

\section{Unitary remainder and the bias bound}
\label{app:shiftedbias}
{In this appendix, we derive the bias bound used in Theorem~\ref{thm:shiftedbias} by controlling the retained expansion terms and the averaged remainder.} This bound holds at every nonnegative time. {Its} reduction to the two time regimes is given in Section~\ref{sec:bias}. Throughout, \(r\ge2\), \(N\ge9(r-1)^3\), \(d=N/[9(r-1)^2]\), and \(S=S_{r,N}(d)\le\cosh(4/3)\). The generic remainder lemmas below use an arbitrary positive integer \(m\). {We} apply them with \(m=r\). Throughout this appendix, \(C\ge1\) denotes a universal constant whose value may increase between bounds. Such constants are independent of \(r,N,L,t\), the coefficients \(h_i\), and the Hermitian operators \(H_i\). Dependence on an expansion order is retained explicitly as \(C^q\), \(C^m\), or \(C^r\). All map norms are induced by the operator norm.

\begin{proposition}[Bias bound before simplification]\label{prop:unitarybias}
There is a universal constant \(C\ge1\) such that, for every \(t\ge0\), the normalized bias satisfies
\begin{equation}
\begin{aligned}
 &{B(\tau)\le}\frac{2S}{Nd^{r-1}}
 \sum_{q=r+1}^{2r-1}\frac{q^{r+1}(C\tau)^q}{\Gamma(q+1)}+S\left[C\tau^2\left(\frac1N+\frac1{d+1}\right)\right]^r.
\end{aligned}
 \label{eq:unitaryglobalbias}
\end{equation}
Here{,} \(\tau=\lambda\Lambda t\). The first contribution bounds the retained terms with \(r<q\le2r-1\). {The} second bounds the averaged remainder after truncation at degree \(2r-1\).
\end{proposition}

\subsection{Block lengths and ordinary matrix derivatives}

{The proof has two parts. We first expand each component average about the ideal evolution and bound its remainder. We then apply the interpolation weights to cancel the first \(r\) expansion terms and bound those that remain. To carry out the first part with ordinary derivatives, we encode the random blocks in a finite array. Its mean will represent the ideal evolution exactly, while its circuit average will approach the component average as the grid is refined.}

{\textbf{Step 1. Generate the blocks.}
For \(\theta>0\), group the indices \(1,\ldots,N\) sequentially. The first index starts a block. After \(v\) indices have been assigned, the next index joins a particular block of size \(n\) with probability \(n/(\theta+v)\), or starts a new block with probability \(\theta/(\theta+v)\). Multiplying these sequential assignment probabilities gives the probability of any particular partition into \(b\) blocks of sizes \(n_1,\ldots,n_b\),}
\begin{equation}
 {
 \frac{\theta^b\Gamma(\theta)}{\Gamma(\theta+N)}
 \prod_{j=1}^b\Gamma(n_j).}
 \label{eq:partitionlaw}
\end{equation}
{The probabilities are normalized by construction and invariant under relabeling the indices. The first \(v\) indices follow the same sequential rule regardless of how many indices are subsequently added. Relabeling invariance therefore gives this rule for any \(v\) distinct indices. A uniform ordering of the blocks produces the prescribed block-length distribution, since}
\begin{equation}
 {
 \frac{\Gamma(N+1)}{\prod_{j=1}^b\Gamma(n_j+1)}
 \frac{1}{\Gamma(b+1)}
 \frac{\theta^b\Gamma(\theta)}{\Gamma(\theta+N)}
 \prod_{j=1}^b\Gamma(n_j)
 =w_\theta(\vec n).}
 \label{eq:block-order-length-law}
\end{equation}
{Independently sample one label \(i_j\) per block with probability
\(p_i\), and set \(w_j=n_j/N\).
At \(\theta=0\) there is one block, while at \(\theta=\infty\) every block
has length one. }

{\textbf{Step 2. Represent the circuit by a finite array.}
For an integer \(M\ge1\), assign each block an independent uniform position \(u_j\in\{1,\ldots,M\}\). Let \(x\) and \(x^{(0)}\) be real arrays with
\(ML\) entries, defined by}
\begin{equation}
 {
 x_{u,i}=\sum_{j=1}^b w_j\delta[u_j=u,\ i_j=i],
 \qquad x^{(0)}_{u,i}=\frac{p_i}{M}.}
 \label{eq:finite-array-definition}
\end{equation}
{Since \(\sum_jw_j=1\), the conditional mean of \(x\), for any fixed grouping, is \(x^{(0)}\). For any real array \(x\), define}
\begin{equation}
\begin{aligned}
 U_{t,M}(x)&=\prod_{u=1}^{M}
 \exp\left(-i\lambda t\sum_{i=1}^L x_{u,i}H_i\right),\\
 F_{t,M}(x)(X)&=U_{t,M}(x)^\dagger XU_{t,M}(x),\\
 F_{t,M}(x^{(0)})(X)&=e^{iHt}Xe^{-iHt}.
 \label{eq:finite-array-evolution}
\end{aligned}
\end{equation}
{The product follows the same convention as the original circuit. For each fixed grouping, distinct positions give a uniform ordering of its blocks. Each occupied position contributes \(e^{-i\lambda t n_jH_{i_j}/N}\), which equals \(n_j\) consecutive elementary gates, and unused positions contribute identity factors. The probability that at least two blocks receive the same grid position is at most \(N(N-1)/(2M)\). Since unitary
conjugation preserves the operator norm, for every bounded operator \(X\),}
\begin{equation}
 {
 \left\|
 \E_\theta F_{t,M}(x)(X)
 -\sum_{\svec\in\mathcal S_N}\pi_\theta(\svec)
       V_{\svec}^\dagger XV_{\svec}
 \right\|
 \le\frac{N(N-1)}{M}\|X\|.}
 \label{eq:grid-circuit-error}
\end{equation}
{Here, the expectation includes the grouping, grid positions, and labels. The bound follows by coupling the two constructions for each grouping and using \(2\|X\|\) on the event of repeated positions.}

{\textbf{Step 3. Differentiate the matrix product.}
For a smooth function \(f\) of a real array, use the ordinary directional derivatives}
\begin{equation}
\begin{aligned}
 f^{(q)}(x)[y_1,\ldots,y_q]
& =
 \left.
 \frac{\partial^q}{\partial s_1\cdots\partial s_q}
 f\left(x+\sum_{j=1}^q s_jy_j\right)
 \right|_{s_1=\cdots=s_q=0},\\
 \|y\|_1&=\sum_{u,i}|y_{u,i}|.
 \end{aligned}
\end{equation}
{Differentiating the exponentials inserts commutators between unitary factors. The inequality \(\|[H_i,X]\|\le2\Lambda\|X\|\), followed by summation over insertion positions, gives}
\begin{equation}
 {
 \left\|F_{t,M}^{(q)}(x)[y_1,\ldots,y_q]\right\|
 \le(2\tau)^q\prod_{j=1}^q\|y_j\|_1.}
 \label{eq:unitaryderivatives}
\end{equation}
{Indeed, the integral formula for each differentiated exponential and the product rule sum over all orders of the insertions. Their absolute weights are bounded by the product of the entrywise norms above. This holds for every real \(x\) because all intermediate Hamiltonians are Hermitian.}

\subsection{A finite expansion with a controlled remainder}

{Condition on the grouping before sampling positions and labels. Let \(e_j\) be the array with a single entry equal to one at \((u_j,i_j)\), and all other entries zero. Then}
\begin{equation}
 {
 Y_j=e_j-x^{(0)},\qquad
 \E Y_j=0,\qquad \|Y_j\|_1\le2,\qquad
 x-x^{(0)}=\sum_{j=1}^b w_jY_j.}
 \label{eq:array-independent-differences}
\end{equation}
{The \(Y_j\) are independent. Thus, any multilinear term in which one \(Y_j\) occurs exactly once vanishes after averaging. In particular,}
\begin{equation}
 {
 \E F_{t,M}^{(1)}(x^{(0)})[x-x^{(0)}]
 =F_{t,M}^{(1)}(x^{(0)})\left[\sum_{j=1}^b w_j\E Y_j\right]=0.}
 \label{eq:mean-first-variation}
\end{equation}
{The following estimate controls the remainder without assuming that \(x-x^{(0)}\) itself is small.}

\begin{lemma}[Average remainder for independent fluctuations]\label{lem:weak}
{Let \(f\) be a \(2m\)-times continuously differentiable function of a finite real vector, with values in a {finite-dimensional} normed space.
Suppose that, at every point and for all directions,
\(\|f^{(2m)}(x)[y_1,\ldots,y_{2m}]\|
\le M_{2m}\prod_{v=1}^{2m}\|y_v\|_1\).
For independent random vectors \(Y_j\) with \(\E Y_j=0\), \(\|Y_j\|_1\le2\), and nonnegative weights \(w_j\),}
\begin{equation}
 {
 \left\|\E f(x_0+y)
 -\sum_{q=0}^{2m-1}
 \frac{\E f^{(q)}(x_0)[y,\ldots,y]}{\Gamma(q+1)}\right\|
 \le\frac{C_{\mathrm w}^m M_{2m}}{\Gamma(m+1)}
       \left(\sum_{j=1}^b w_j^2\right)^m,
 \qquad y=\sum_{j=1}^b w_jY_j.}
 \label{eq:weakremainder}
\end{equation}
{The term with \(q=0\) is \(f(x_0)\). The constant \(C_{\mathrm w}\) is universal and independent of the vector dimension. We prove this estimate in Section~\ref{app:weak}.}
\end{lemma}

\begin{lemma}[Block-fraction moment]\label{lem:mesh}
{For the grouping rule above and every integer \(m\ge1\),}
\begin{equation}
 {
 \E_\theta\left(\sum_{j=1}^b w_j^2\right)^m
 \le\Gamma(m+1)\left(\frac1N+\frac1{\theta+1}\right)^m.}
 \label{eq:mesh}
\end{equation}
{At \(\theta=\infty\), the left-hand side equals \(N^{-m}\).}
\end{lemma}
\begin{proof}
{Since \(\sum_jw_j=1\), Jensen's inequality gives}
\begin{equation}
 {
 \left(\sum_jw_j^2\right)^m\le\sum_jw_j^{m+1}.}
 \label{eq:meshjensen}
\end{equation}
{The expectation on the right-hand side is the probability that \(m+1\) independent uniform samples of the original indices belong to a common block. After \(j\) successful samples, let \(v\le j\) be the number of distinct indices sampled. The conditional probability of another success is}
\begin{equation}
 {
 \frac vN+\left(1-\frac vN\right)\frac v{\theta+v}
 \le j\left(\frac1N+\frac1{\theta+1}\right).}
 \label{eq:meshstep}
\end{equation}
{Multiplying for \(j=1,\ldots,m\) proves the claim. At \(\theta=\infty\), all weights equal \(1/N\).}
\end{proof}

{Write \(f=F_{t,M}\), \(x_0=x^{(0)}\), and define the averaged expansion terms directly as operator maps}
\begin{equation}
 {
 T_q(\theta)=\E_\theta f^{(q)}(x_0)[x-x_0,\ldots,x-x_0],
 \qquad q\ge1.}
 \label{eq:array-expansion-terms}
\end{equation}
{The dependence on \(t\) and \(M\) is suppressed in \(T_q\).
The index \(q\) is the expansion order in \(x-x_0\).
Applying the two lemmas with \(m=r\) gives}
\begin{equation}
 {
 \E_\theta f(x)
 =f(x_0)+\sum_{q=1}^{2r-1}\frac{T_q(\theta)}{\Gamma(q+1)}
       +\mathcal R_\theta(t).}
 \label{eq:finiteexpansion}
\end{equation}
{First apply Lemma~\ref{lem:weak} conditional on the grouping, with \(M_{2r}=(2\tau)^{2r}\) from Eq.~\eqref{eq:unitaryderivatives}.
Then average over the grouping and use Lemma~\ref{lem:mesh}. Explicitly,}
\begin{equation}
 {\begin{aligned}
 \|\mathcal R_\theta(t)\|
 &\le\frac{C_{\mathrm w}^r(2\tau)^{2r}}{\Gamma(r+1)}
 \E_\theta\left(\sum_jw_j^2\right)^r,\\
 &\le C_{\mathrm w}^r(2\tau)^{2r}
 \left(\frac1N+\frac1{\theta+1}\right)^r,\\
 &\le\left(C\tau^2\left(\frac1N+\frac1{\theta+1}\right)\right)^r.
 \end{aligned}}
 \label{eq:remainderbound}
\end{equation}

\subsection{Interpolation cancels the retained terms}

\begin{lemma}\label{lem:moments}
{For \(1\le q\le N\), the terms in
Eq.~\eqref{eq:array-expansion-terms} have the rational form}
\begin{equation}
 {
 T_q(\theta)=T_q(\infty)+\sum_{j=1}^{q-1}\frac{C_{q,j}}{\theta+j},
 \qquad T_q(-N)=0,
 \qquad \|C_{q,j}\|\le q(C\tau)^q.}
 \label{eq:momentpartialfractions}
\end{equation}
{Here, \(C_{q,j}\) are the residues, namely the coefficients of \(1/(\theta+j)\), and are operator maps. Evaluation at \(-N\) is defined by rational continuation. The bound is independent of the grid size \(M\).}
\end{lemma}
\begin{proof}
{\textbf{Step 1. Identify the poles.}
Expand the \(q\) factors \(x-x_0\). Each term is an ordinary joint moment of at most \(q\) entries of \(x\), multiplied by fixed entries of \(x_0\). Such a moment can be computed by sampling original indices uniformly with replacement. If \(v\) distinct indices occur and their restriction grouping has \(b\) blocks, its dependence on \(\theta\) is a nonnegative constant times}
\begin{equation}
 {
 h_{b,v}(\theta)=
 \frac{\theta^{b-1}}{\prod_{j=1}^{v-1}(\theta+j)},
 \qquad 1\le b\le v\le q.}
 \label{eq:basis}
\end{equation}
{Thus, every term is bounded at infinity and has only simple poles at \(-1,\ldots,-(q-1)\), proving the stated rational form.}

{\textbf{Step 2. Evaluate at \(-N\).}
Temporarily enumerate the \(ML\) array entries by \(\alpha\). Let \(K_\alpha=Nx_\alpha\) count original indices assigned to entry \(\alpha\), and put \(p_\alpha=x_{0,\alpha}\). For nonnegative integers \(q_\alpha\) with \(\sum_\alpha q_\alpha=q\le N\), the sequential grouping rule gives}
\begin{equation}
 {
 \E_\theta\prod_\alpha\prod_{v=0}^{q_\alpha-1}(K_\alpha-v)
 =
 \frac{\Gamma(N+1)}{\Gamma(N-q+1)}
 \frac{\prod_\alpha\prod_{v=0}^{q_\alpha-1}(\theta p_\alpha+v)}
      {\prod_{v=0}^{q-1}(\theta+v)}.}
 \label{eq:countmoments}
\end{equation}
{To see this, choose \(q\) distinct original indices. After \(v\) assignments, the next index enters entry \(\alpha\) with probability \((k_\alpha+\theta p_\alpha)/(\theta+v)\), where \(k_\alpha\) counts previous assignments to that entry. Multiplication gives Eq.~\eqref{eq:countmoments}. At \(\theta=-N\), the right-hand side becomes \(\prod_\alpha\prod_{v=0}^{q_\alpha-1}(Np_\alpha-v)\). Falling products span ordinary polynomials, so the continuation of every polynomial moment of total degree at most \(N\) equals evaluation at \(x=x_0\). In particular, \(T_q(-N)=0\).}

{\textbf{Step 3. Bound the residues.}
For \(1\le j<v\le q\),}
\begin{equation}
 {
 \frac{|\operatorname{Res}_{\theta=-j}h_{b,v}(\theta)|}
      {h_{b,v}(j)}
 =
 \frac{\Gamma(j+v)}
      {\Gamma(j+1)\Gamma(j)\Gamma(v-j)}
 \le qC^q.}
 \label{eq:rational-factor-residue-bound}
\end{equation}
{To obtain the last inequality, factor the ratio as}
\begin{equation}
{
 j\frac{\Gamma(j+v)}{\Gamma(2j+1)\Gamma(v-j)}
 \frac{\Gamma(2j+1)}{\Gamma(j+1)^2}
 \le j\,2^{3j+v-1}\le q\,16^q.
}
\label{eq:residue-gamma-estimate}
\end{equation}
{Each gamma quotient is a coefficient in the binomial expansion of \((1+1)^n\), with \(n=j+v-1\) and \(n=2j\), respectively. At the positive parameter \(\theta=j\), all probabilities of the sampling patterns sum to one. Thus, their absolute residue weights sum to at most \(qC^q\). For each pattern, the derivative in Eq.~\eqref{eq:unitaryderivatives}, evaluated on coordinate unit vectors or \(x_0\), has norm at most \((2\tau)^q\). Expanding the \(q\) differences \(x-x_0\) produces at most \(2^q\) terms. Absorbing these factors into \(C^q\) proves the residue bound.}
\end{proof}

{For \(q\le r\), all poles of \(T_q\) belong to the interpolation space \(\R_r\). Exact interpolation therefore gives \(\sum_k\beta_kT_q(\theta_k)=T_q(-N)=0\). For \(q>r\), only poles with \(r\le j<q\) remain. With the error functional \(\mathcal E\) defined in Eq.~\eqref{eq:interpolation-error-functional},}
\begin{equation}
{
 \sum_k\beta_kT_q(\theta_k)
 =\sum_{j=r}^{q-1}C_{q,j}
 \mathcal E\left(\frac1{\theta+j}\right).
}
\label{eq:retained-pole-sum}
\end{equation}
{There are at most \(q\) summands. Multiplying the residue bound \(q(C\tau)^q\) by the bound \(2Sq^{r-1}/(Nd^{r-1})\) from Eq.~\eqref{eq:positivepoleresidual} gives}
\begin{equation}
 \begin{aligned}
\sum_{k=0}^{r-1}\beta_kT_q(\theta_k)&=0,
                   \qquad 1\le q\le r,\\
 \left\|\sum_{k=0}^{r-1}\beta_kT_q(\theta_k)\right\|
& \le\frac{2S q^{r+1}(C\tau)^q}{Nd^{r-1}},
                   \qquad r+1\le q\le2r-1.
 \end{aligned}
 \label{eq:highercancel}
\end{equation}
{There are fewer than \(q\) unmatched poles. The hypothesis of the residual bound holds because \(2r-1\le N/2\).}

\begin{proof}[Proof of Proposition~\ref{prop:unitarybias}]
{Multiply Eq.~\eqref{eq:finiteexpansion} by \(\beta_k\) at each node and sum. Since \(\sum_k\beta_k=1\), the constant term is the ideal evolution. Equation~\eqref{eq:highercancel} bounds the retained terms, and Eq.~\eqref{eq:remainderbound}, with \(\theta_k\ge d\), bounds the remainders. Therefore,}
\begin{equation}
 \begin{aligned}
 &{ \left\|\sum_k\beta_k\E_{\theta_k}F_{t,M}(x)-F_{t,M}(x_0)\right\|} \le{
 \frac{2S}{Nd^{r-1}}
 \sum_{q=r+1}^{2r-1}\frac{q^{r+1}(C\tau)^q}{\Gamma(q+1)}
 +S\left[C\tau^2\left(\frac1N+\frac1{d+1}\right)\right]^r.}
 \end{aligned}
 \label{eq:finite-grid-bias-bound}
\end{equation}
{Replacing the grid averages by the original circuit averages adds at most \(SN(N-1)/M\), by Eq.~\eqref{eq:grid-circuit-error}. Taking \(M\to\infty\) removes this error without changing either term on the right-hand side. Applying the resulting map bound to \(\mathcal Q\), and taking its
expectation in the initial state, proves the normalized bias bound. The simplification using \(d=N/[9(r-1)^2]\) is given in the proof of Theorem~\ref{thm:shiftedbias}.}
\end{proof}

\subsection{Proof of the average remainder bound}
\label{app:weak}

{We now prove Lemma~\ref{lem:weak}. Averaging removes the linear term from each independent increment. Consequently, a product of \(m\) such differences contains at least \(2m\) derivatives and can be placed entirely in the remainder. Products with fewer differences supply the retained polynomial and a further remainder.

\textbf{Step 1. Separate products with at least \(m\) differences.}
Define averaging
operators \(L_j\) and differences \(D_j\) by}
\begin{equation}
\begin{aligned}
 L_jf(x)&=\E f(x+w_jY_j),\\
  D_j&=L_j-I,\\
 \left(\prod_{j=1}^bL_j\right)f(x_0)
 &=\E f\left(x_0+\sum_{j=1}^bw_jY_j\right).
  \label{eq:averagingoperators}
 \end{aligned}
\end{equation}
{Here, \(I\) is the identity on functions. The averaging
operators commute by independence. Since \(\E Y_j=0\), Taylor's
formula with an integral remainder gives the exact identity}
\begin{equation}
 {
 D_jf(x)=w_j^2\int_0^1(1-u)\,
 \E f^{(2)}(x+uw_jY_j)[Y_j,Y_j]\,du.}
 \label{eq:defect}
\end{equation}
{Expand \(L_j=I+D_j\). Separate subsets with fewer than \(m\)
indices from the rest, classifying each remaining subset by its first
\(m\) indices. Then}
\begin{equation}
 {
 \prod_{j=1}^bL_j
 =
 \sum_{\substack{A\subseteq\{1,\ldots,b\}\\|A|<m}}\prod_{j\in A}D_j
 +\sum_{1\le i_1<\cdots<i_m\le b}
 D_{i_1}\cdots D_{i_m}\prod_{j=i_m+1}^bL_j.}
 \label{eq:productidentity}
\end{equation}
{Empty products equal \(I\), and the last sum is absent if
\(b<m\). Put \(Q_w=\sum_jw_j^2\).
Applying Eq.~\eqref{eq:defect} to the \(m\) differences bounds the
last sum by}
\begin{equation}
 {
 2^m M_{2m}
 \sum_{i_1<\cdots<i_m}\prod_{v=1}^m w_{i_v}^2
 \le\frac{2^mM_{2m}}{\Gamma(m+1)}Q_w^m.}
 \label{eq:rdefects}
\end{equation}
{The remaining averages preserve a uniform derivative bound.

\textbf{Step 2. Expand products with fewer than \(m\) differences.}
The empty subset contributes \(f(x_0)\) exactly.
For a subset \(A\) of size \(1\le s<m\), apply Eq.~\eqref{eq:defect}
\(s\) times and expand \(f^{(2s)}\) about \(x_0\) through degree
\(2m-2s-1\). Its remainder is at most}
\begin{equation}
 {
 \frac{2^{2m-s}M_{2m}}{\Gamma(2m-2s+1)}
 \prod_{j\in A}w_j^2
 \left(\sum_{j\in A}w_j\right)^{2m-2s}.}
 \label{eq:weaksubsetremainder}
\end{equation}
{The argument of \(f^{(2s)}\) is shifted from \(x_0\) by
\(\sum_{j\in A}u_jw_jY_j\), whose norm is at most
\(2\sum_{j\in A}w_j\). This gives the last factor in
Eq.~\eqref{eq:weaksubsetremainder}. Each pair of derivative directions,
together with its integral \(\int_0^1(1-u_j)du_j\), contributes at
most \(2\). The \(2m-2s\) remaining directions contribute the factor
\(2^{2m-2s}\).
Using}
\begin{equation}
\begin{aligned}
 \left(\sum_{j\in A}w_j\right)^{2m-2s}
 &\le s^{m-s}Q_w^{m-s},\\
 \sum_{|A|=s}\prod_{j\in A}w_j^2
& \le\frac{Q_w^s}{\Gamma(s+1)},
 \label{eq:weighted-subset-moment-bounds}
 \end{aligned}
\end{equation}
{the total remainder is bounded by \(A_mM_{2m}Q_w^m\), where}
\begin{equation}
 {
 A_m=\frac{2^m}{\Gamma(m+1)}
 +\sum_{s=1}^{m-1}
 \frac{2^{2m-s}s^{m-s}}{\Gamma(2m-2s+1)\Gamma(s+1)}.}
 \label{eq:weakconstant}
\end{equation}
{Set \(k=m-s\), and use
\(\Gamma(m+1)/\Gamma(m-k+1)\le m^k\) and \((m-k)^k\le m^k\).
Bounding the resulting sum by the exponential series gives}
\begin{equation}
 {
 A_m\le\frac{2^m}{\Gamma(m+1)}
 \sum_{k=0}^{m-1}\frac{(2m)^{2k}}{\Gamma(2k+1)}
 \le\frac{C_{\mathrm w}^m}{\Gamma(m+1)}.}
 \label{eq:weakexplicitconstant}
\end{equation}
{\textbf{Step 3. Identify the retained polynomial.}
Replace every \(w_j\) by \(zw_j\), with real \(z\).
The omitted terms are of order \(z^{2m}\), while the retained expression
is a polynomial of degree at most \(2m-1\). Thus, the retained polynomial
is the Taylor polynomial of \(\E f(x_0+zy)\) about \(z=0\).
Its coefficient of \(z^q\) is}
\begin{equation}
 {
 \left.\frac1{\Gamma(q+1)}\frac{d^q}{dz^q}
 \E f(x_0+zy)\right|_{z=0}
 =\frac{\E f^{(q)}(x_0)[y,\ldots,y]}{\Gamma(q+1)},
 \qquad 0\le q\le2m-1.}
 \label{eq:expected-taylor-term}
\end{equation}
{Summing these coefficients at \(z=1\) gives the retained terms in
Eq.~\eqref{eq:weakremainder}. Combining this identity with
the remainder bound above completes the proof.}

\section{Full circuit sampling-variance}
\label{app:variance}
{In this appendix, we bound the full circuit sampling-variance without assuming dominance of its zero-time term.} We consider the coefficients
used in the main text. Each selected circuit expectation is
assumed exact. Write $S=S_{r,N}(d)$ and $\Delta S=S-1$.

\begin{lemma}[Distance from independent sampling]\label{lem:distance}
The coefficients of Corollary~\ref{cor:variance} obey
\begin{equation}
 \sum_{\svec\in\mathcal S_N}|c_{\svec}-\pi_\infty(\svec)|
 \le\Delta S,\qquad
 \Delta S=S-1.
 \label{eq:distance}
\end{equation}
\end{lemma}
\begin{proof}
Equation~\eqref{eq:betaclosed} gives
\begin{equation}
 \beta_{r-1}
 =\frac{\prod_{\ell=0}^{r-2}(N+\theta_\ell)}
 {\prod_{j=1}^{r-1}(N-j)}>1.
\label{eq:independent-node-weight}
\end{equation}
Apply the triangle inequality to
$(\beta_{r-1}-1)\pi_\infty+\sum_{k=0}^{r-2}\beta_k\pi_{\theta_k}$.
Normalization of the positive components gives
\begin{equation}
 \sum_{\svec\in\mathcal S_N}|c_{\svec}-\pi_\infty(\svec)|
 \le\beta_{r-1}-1+\sum_{k=0}^{r-2}|\beta_k|
 =S-1.
\label{eq:coefficient-distance-from-independent-sampling}
\end{equation}
\end{proof}

\begin{proposition}[Full circuit sampling-variance]\label{prop:observable}
For $t\ge0$, let $\Lambda=\max_i\norm{H_i}$.
The coefficients of Corollary~\ref{cor:variance} satisfy
\begin{equation}
\begin{aligned}
 &\frac{\Var_q\left(W_{\svec}
 \langle\mathcal Q(t)\rangle_{\svec}\right)}{\norm{\mathcal Q}^2}\le\frac{8S(\lambda\Lambda t)^2}{N}
       +(S+3)\Delta S.
\end{aligned}
 \label{eq:observablebound}
\end{equation}
Under Eq.~\eqref{eq:shiftchoice}, the
second-moment bound independently gives
\begin{equation}
 \frac{\Var_q\left(W_{\svec}
 \langle\mathcal Q(t)\rangle_{\svec}\right)}{\norm{\mathcal Q}^2}
 \le Z^2\le \cosh^2(4/3).
 \label{eq:shiftedfullvariance}
\end{equation}
\end{proposition}
\begin{proof}
Let $f(\svec)=\langle\mathcal Q(t)\rangle_{\svec}$ and
$\overline f=\E_{\pi_\infty}f$. The gate labels are independent under
$\pi_\infty$. If $f^{(j)}$ denotes the value after replacing
the $j$th label by an independent copy, with expectation also
taken over that copy, the Efron--Stein
inequality gives
\begin{equation}
 \Var_{\pi_\infty}f
 \le\frac12\sum_{j=1}^N
 \E_{\pi_\infty}\left[(f-f^{(j)})^2\right].
 \label{eq:efronstein}
\end{equation}
The law of total variance and Jensen's inequality establish
variance tensorization by induction over the independent labels.
Conditional on all other labels, the replacement difference has
second moment twice the conditional variance, giving
Eq.~\eqref{eq:efronstein}.
An integral bound on the difference between two single-gate Heisenberg evolutions bounds the change caused by replacing one gate by
$4\lambda\Lambda t\norm{\mathcal Q}/N$. Hence
\begin{equation}
 \Var_{\pi_\infty}f
 \le\frac{8(\lambda\Lambda t)^2\norm{\mathcal Q}^2}{N}.
\label{eq:independent-circuit-variance-bound}
\end{equation}
Also,
$\sum_{\svec\in\mathcal S_N}\left||c_{\svec}|-\pi_\infty(\svec)\right|
\le\Delta S$.
In the following expressions, $W=W_{\svec}$ and
$f=f(\svec)$ with $\svec$ sampled from $q_{\svec}$, and
unsubscripted expectation and variance refer to this  {sample}.
Expanding $\E[(Wf-\overline f)^2]$, bounding
$|f|,|\overline f|\le\norm{\mathcal Q}$, and applying
Lemma~\ref{lem:distance} gives
\begin{equation}
\begin{aligned}
 \Var(Wf)
 &\le Z\Var_{\pi_\infty}f
 +\norm{\mathcal Q}^2\left(
 Z-1+(Z+2)\Delta S\right){,}\\
 &\le S\Var_{\pi_\infty}f
 +\norm{\mathcal Q}^2(S+3)\Delta S.
\end{aligned}
\label{eq:signed-circuit-variance-bound}
\end{equation}
This proves Eq.~\eqref{eq:observablebound}.
The last assertion follows from
$\Var(Wf)\le\E[(Wf)^2]\le Z^2\norm{\mathcal Q}^2$ and
Corollary~\ref{cor:variance}.
\end{proof}

The same uniform second-moment bound holds for the constructive
component sampler in Eq.~\eqref{eq:componentsampling}.
Consequently, its full circuit sampling complexity is
$\mathcal{O}\left(\max\{1,\varepsilon_{\rm stat}^{-2}\}\right)$ at arbitrary
time, for every \(\varepsilon_{\rm stat}>0\).

\section{Gate complexity bounds}\label{app:gates}
{In this appendix, we derive the gate complexity needed to meet the target precision and the total gate complexity over independent circuit samples.} Let \(\tau=\lambda\Lambda t\ge0\), \(\varepsilon>0\), and \(\ell_\varepsilon=\log(e+\varepsilon^{-1})\).
Theorem~\ref{thm:shiftedbias} has a universal constant $C$,
so choosing the smallest integer $r\ge2$ satisfying
\begin{equation}
 r\log2\ge\ell_\varepsilon
 \label{eq:orderchoice}
\end{equation}
gives $r=\Theta(\ell_\varepsilon)$ uniformly for $\varepsilon>0$.
Round the following expression upward to obtain $N$,
\begin{equation}
 9r^3+2Cr^2\max\{1,\tau^2\},\qquad a=N-r.
 \label{eq:depthchoice}
\end{equation}
Then $N\ge9r^3$, and both branches of Theorem~\ref{thm:shiftedbias} imply that the normalized bias \(B(\tau)\) obeys
\begin{equation}
 B(\tau)\le\left(\frac{Cr^2\max\{1,\tau^2\}}{N}\right)^r
 \le2^{-r}\le(e+\varepsilon^{-1})^{-1}<\varepsilon.
\label{eq:gate-choice-bias-guarantee}
\end{equation}
For \(\tau\le1\), this uses \(\tau^{r+1}\le1\). The additional \(r^2\) term in the depth is absorbed by \(r^3\). Integer rounding changes only a universal constant in
\begin{equation}
 N_{\mathrm{qSHIFT}^{+}}
 =\mathcal{O}\left(\tau^2\ell_\varepsilon^2+\ell_\varepsilon^3\right).
 \label{eq:quadraticgateproof}
\end{equation}
The two terms are retained because $r^3$ can dominate when
 {the target precision is tightened} at fixed time.
In particular, for \(0\le\tau\le1\), this construction gives \(N=\mathcal{O}(\ell_\varepsilon^3)\). For \(\varepsilon\ge1\), the order stays bounded and the sufficient depth is \(N=\mathcal{O}(1+\tau^2)\).

For normalized exact circuit expectations and any \(\varepsilon_{\rm stat}>0\), choose \(n_{\rm samp}=\max\{1,\lceil\cosh^2(4/3)/\varepsilon_{\rm stat}^2\rceil\}\) independent component samples.
The variance of  {the resulting estimator} is at most $\varepsilon_{\rm stat}^2$.
The total simulation gate complexity over these samples is
\begin{equation}
 n_{\rm samp}N
 =\mathcal{O}\left(
 (\tau^2\ell_\varepsilon^2+\ell_\varepsilon^3)
 \max\{1,\varepsilon_{\rm stat}^{-2}\}\right).
 \label{eq:totalgates}
\end{equation}
 {The target precisions for the algorithmic bias and statistical error are specified separately.}
This count excludes state preparation, readout, classical
preprocessing, and synthesis of the  {gates used in qDRIFT~\cite{Campbell2019}}.
If bounded measurement outcomes are used instead of exact
expectations, the same second-moment argument bounds their
total variance, with the measurement implementation cost
accounted for separately.

At fixed matching order, a sufficient depth valid for every \(\tau\ge0\) is
\begin{equation}
 N=\mathcal{O}\left(r^3+r^2\max\{1,\tau^2\}\varepsilon^{-\frac1r}\right).
 \label{eq:fixedorderquadratic}
\end{equation}
The logarithmic choice of order in Eq.~\eqref{eq:orderchoice}
removes this  {algebraic dependence on inverse target precision} while preserving the
quadratic dependence on time.
No  {time-dependent restriction on the target precision} is used in either construction.

\end{document}